\documentclass[a4paper,12pt]{article}
\usepackage[T1]{fontenc}
\pdfoutput=1

\usepackage{jheppub}
\usepackage{macro}
\usepackage{appendix}
\usepackage{comment}
\usepackage{array}
\usepackage{yfonts}
\usepackage{comment}
\usepackage{amsthm}
\usepackage{tikz-cd}
\usepackage{amsmath,amssymb}
\usepackage{tikz}
\usepackage{pgfkeys}
\usepackage{pgfopts}
\usepackage{mathrsfs}
\usepackage{xcolor}
\usepackage{young}
\usepackage{youngtab}
\usepackage{ytableau}
\usepackage{titlesec}
\usetikzlibrary{decorations.pathreplacing}

\usepackage{tikz}

\titleformat{\paragraph}
{\normalfont\normalsize\bfseries}{\theparagraph}{1em}{}
\titlespacing*{\paragraph}
{0pt}{3.25ex plus 1ex minus .2ex}{1.5ex plus .2ex}

\newcommand{\Tr}{\operatorname{Tr}}

\usetikzlibrary{matrix,calc,positioning,decorations.markings,decorations.pathmorphing,decorations.pathreplacing
}
\usetikzlibrary{arrows,cd,shapes}

\title{\textbf Double-copy asymptotic symmetries I: in the critical dimension}

\author[a,b]{Federico Manzoni}

\affiliation[a]{Mathematics and Physics department, Roma Tre, Via della Vasca Navale 84, Rome, Italy}
\affiliation[b]{INFN Roma Tre Section, Physics department, Via della Vasca Navale 84, Rome, Italy}
\emailAdd{federico.manzoni@uniroma3.it, ORCID ID: 0000-0002-9979-6154}

\abstract{ We investigate the convolutional double-copy of massless \(p\)-form gauge theories in the critical dimension \( D_c = 2p+2. \) Starting from two single-copy \(p\)-form fields in Lorenz gauge, together with a biadjoint spectator scalar, we construct the double-copy bi-form \( \mathfrak{DC}_{p;p} := C_p \circ \Phi^{-1} \circ \widetilde C_p \) and we decompose it into a tower of irreducible components. Thus the double-copy of two \(p\)-forms produces a multiplet containing a \(2p\)-form, a family of two-column mixed-symmetry fields and trace descendants. Specifically, the double-copy multiplet always contains either the graviton or the graviton's dual field and thus always contains on-shell gravitational degrees of freedom. Hence in this sense "$p$-form gauge $\times$ $p$-form gauge $=$ dual gravity". Using the method of regions, we compute the fall-offs of the double-copy field and the corresponding polyhomogeneous expansions of the gauge parameters; both are inherited directly from the single-copy data. We show that the asymptotic charges associated with the projected double-copy fields are controlled by a universal object: a "field strength" for the double-copy field. Our results provide a systematic construction of finite $\mathcal{O}(1)$ and non-vanishing asymptotic charges for hook and window mixed symmetry fields consistent with the asymptotic charges of form gauge fields, $\text{BMS}_4$-supertranslations and generalizing the Curtright (2,1) field asymptotic charges.}

\begin{document}

\maketitle

\section{Introduction}

The infrared structure of gauge theories and gravity has undergone a profound reexamination in recent years, largely driven by the discovery of deep connections between asymptotic symmetries, soft theorems and memory effects \cite{strominger2018lectures,Ciambelli:2022vot,Manzoni:2025gxw,Esmaeili:2020eua,Heissenberg:2019fbn}. Starting from the modern interpretation of Bondi--Metzner--Sachs symmetries \cite{Bondi:1962px,Sachs:1962wk,PhysRev.128.2851} and their relation to Weinberg soft theorems \cite{Weinberg:1965nx,Strominger:2013jfa,He:2014laa}, it has become increasingly clear that large gauge transformations at null infinity encode universal infrared properties of massless field theories. In fact, similar structures were subsequently identified in electrodynamics  \cite{He:2014cra,Pasterski:2015zua}, Yang-Mills theory \cite{Strominger_2014,He:2015zea}, $p$-forms gauge theories \cite{Afshar:2018apx,Manzoni:2024tow,manzf,Francia:2018jtb,Campiglia:2018see,Henneaux:2018cst}, higher-spin theories \cite{Campoleoni:2017mbt,Campoleoni:2018uib} and mixed symmetry tensor gauge theories \cite{Manzoni:2025zmi,Manzoni:2026skv}, thanks to the established connection with soft theorems \cite{Weinberg:1964ew,Bork:2015fla,Strominger:2014pwa,He_2014,Larkoski_2014,Sen:2017xjn} and memory effects \cite{Afshar_2019,Jokela:2019apz,Ball_2019,PhysRevLett.117.061102}. Asymptotic symmetries are also studied in arbitrary spacetime dimension \cite{Campoleoni:2019ptc,Campoleoni:2020ejn,He:2019jjk,He:2019pll,Henneaux:2019yqq}, different backgrounds \cite{Henneaux:1985tv, Brown:1986nw, Esmaeili:2019mbw, Esmaeili:2021szb, Campoleoni:2023eqp} and in more general contexts such as holographic correspondence \cite{Barnich:2010eb}, duality in gauge theories \cite{Manzoni:2024tow,manzf,Manzoni:2025zmi,Manzoni:2026skv}, convolutional double-copy in four dimensions \cite{Ferrero:2024eva}, gravisolitons \cite{Manzoni:2021dij,Manzoni:2024agc} and extended to higher order asymptotic expansions \cite{Romoli:2024hlc,Romoli:2025map} and to subleading sectors \cite{Campiglia:2016efb,Campiglia:2016jdj}. Asymptotic symmetries have also motivated mathematical study in PDEs system, geometry and algebra the list of which includes, but is not limited to \cite{manz4,Medeiros_2003,manzopde, Anderson1992IntroductionTT,Borthwick:2023lye}.

An important aspect of this program concerns the role of exotic gauge fields such as higher form and mixed symmetry tensors. Asymptotic symmetries associated with exotic gauge theories were studied, for example, in \cite{Afshar:2018apx,Manzoni:2024tow,Manzoni:2025zmi,Manzoni:2026skv,Romoli:2024hlc,Romoli:2025map}, where it was shown that large exotic gauge transformations at null infinity lead to finite and non-vanishing asymptotic charges \cite{Afshar:2018apx,Manzoni:2024tow,Manzoni:2025zmi} and to a tower of renormalizable (in symplectic sense) charges at least in the realm of $p$-form field \cite{Romoli:2024hlc,Romoli:2025map}. In four spacetime dimensions, the asymptotic structure of 2-form gauge fields was analysed in \cite{Campiglia:2018see,Francia:2018jtb,Henneaux:2018cst}, revealing a non-trivial dual relation between scalar asymptotic charges and large gauge transformations of 2-form fields. More recently, higher-form structures at null infinity were further investigated from the perspective of celestial holography in \cite{Donnay:2022aba} and a possible explicit relation between asymptotic symmetries and higher-form symmetries in $p$-form gauge theories was established in \cite{Manzoni:2024tow}. 

At the same time, the double-copy program has uncovered remarkable relations between gauge theories and gravity. Originally formulated in the context of scattering amplitudes through color-kinematics duality \cite{Bern:2008qj,Bern:2010ue}, the double-copy was later extended to classical solutions \cite{Monteiro:2014cda,Luna:2015paa,Goldberger:2016iau,Luna:2016due}, BRST structures \cite{Borsten:2020zgj,Godazgar:2022jxm} and off-shell formulations \cite{Anastasiou:2014qba,Anastasiou:2018rdx,LopesCardoso:2018xes}. Comprehensive reviews can be found in \cite{Borsten:2020bgv,Bern:2019prr,Bern:2022wqg,Adamo:2022dcm}.

Among the various incarnations of the double-copy, the convolutional approach developed in \cite{Anastasiou:2014qba,Luna:2020adi,Borsten:2019prq,Borsten:2021hua} is particularly suited to the study of asymptotic structures, since it directly relates spacetime fields and gauge symmetries through convolutions of gauge-theory data. In this framework, gravitational multiplets emerge from bilinear combinations of gauge fields, together with a spectator biadjoint scalar ensuring the proper matching of gauge symmetries.

Recently, these ideas were applied to asymptotic symmetries in \cite{Ferrero:2024lrm}, where it was shown that large gauge transformations of Maxwell theory in four dimensions generate, through the convolutional double-copy, BMS$_4$- supertranslations together with asymptotic symmetries of Kalb--Ramond-type 2-form fields and scalar asymptotic charges. One of the main outcomes of that analysis was the observation that logarithmic polyhomogeneous terms naturally emerge in the asymptotic expansion of the gauge parameters and are in fact necessary in order for the corresponding asymptotic charges to be non-vanishing. In this sense, the convolutional double-copy not only reproduces known asymptotic structures but also organises them into a unified infrared framework. 

The purpose of the present work is to generalise this construction from Maxwell theory to $p$-form gauge fields. In fact, the string spectrum motivates extending the Lagrangian double copy to fields
with several indices and to products of more than two factors: products of spacetime-indexed oscillators
give rise to both totally symmetric higher-spin states and mixed
symmetry tensor states ~\cite{green_schwarz_witten_2012,Green:2012pqa,Polchinski:1998rq,Polchinski:1998rr}. This suggests using the
double and multiple copy\footnote{Multiple copy of $N$ form fields is currently under study in an ongoing work alongside the case of double copy between forms of different degrees outside the critical dimension \cite{manz+,manz++}.} to study how different tensor sectors can arise from common
gauge-field constituents at the free level. The choice of use differential form fields is due to the fact that a \(p\)-form, viewed as a section of the $p$-exterior power of the cotangent bundle, supplies the antisymmetric indices of one column of a Young diagram. Tensor products of forms followed by Young projection thus
give a uniform construction of symmetric, antisymmetric and mixed-symmetry
tensors~\cite{Medeiros_2003, manz4}. The same choice has a cohomological advantage: for an Abelian \(p\)-form,
the exterior derivative defines both the gauge transformation and the field strength,
while \(d^2=0\) implies gauge invariance and the Bianchi identity. In the multiform description, an exterior derivative acts
on each antisymmetric block. Together with Young projection, these
derivatives underlie the generalized de Rham complexes used to describe
mixed-symmetry gauge fields. The same $p$-forms building blocks thus organize both the tensor content and the differential structure of its gauge theories,
providing a framework for studying when a curvature admits a potential
and what cohomological obstructions can arise.

More precisely, we investigate the asymptotic behaviour of massless higher-form gauge theories and analyse the corresponding convolutional double-copy structures at null infinity. Our goal is to understand how the infrared structures identified in the spin-one case extend to arbitrary differential-form degree and how they are inherited by the corresponding double-copy fields. In fact, higher-form gauge theories provide a particularly natural arena for this analysis. Their gauge symmetries are generated by differential forms rather than scalar parameters, leading to richer asymptotic structures on the celestial sphere. Moreover, antisymmetric tensor fields appear ubiquitously in string theory, supergravity and higher-spin constructions, where they often play a central geometric role \cite{green_schwarz_witten_2012,cecotti_2015,lYi:1998icc}. Finally, this double-copy application can explain how the asymptotic symmetries of higher-degree forms are related (in a sense break down) to the asymptotic symmetries of lower-degree forms.

In this work we focus on massless $p$-form gauge fields in Lorenz gauge in critical dimension $D_c=2p+2$ and study the asymptotic behaviour of the corresponding large gauge transformations by means of the method of regions \cite{Beneke:1997zp,Smirnov:2002pj}. We show that logarithmic polyhomogeneous expansions persist in arbitrary degree and that, exactly as in the spin-one case, these logarithmic contributions are required in order for the corresponding asymptotic charges to be non-trivial. We then formulate a higher-form convolutional double-copy construction and we decompose the double-copy field in its irreducible components. Interesting, for every $p>1$, the double-copy field contains dual gravity, i.e. a hook type mixed symmetry tensor dual to the graviton, while for $p=1$ contains the graviton itself. In this sense the higher-form convolutional double-copy invoke for "$p$-form gauge $\times$ $p$-form gauge $=$ dual gravity". We determine the asymptotic behaviour of the resulting fields, showing that their infrared structure is entirely inherited from that of their single-copy constituents and can be written in terms of a universal object. In the case $p=1$ we recover previous results form \cite{Ferrero:2024lrm} and specifically BMS$_4$-supertranslations. However, these result are recovered following different steps. In particular we not assume an overleading $\log \omega$ term in the expansion of the Fourier coefficient of the single copy parameter but a leading complex coefficient. Moreover we consider a priori different asymptotic charge, borrowed from the asymptotic charges of $p$-forms and the Curtrigth field (2,1) \cite{manzf,Manzoni:2024tow,Manzoni:2026skv}.

The paper is organised as follows. In Section \ref{sec:2} we prepare our setup by reviewing the properties of $p$-form gauge theories and by formulating higher-form convolutional double-copy. In Section \ref{sec:3} we analyse the asymptotic behaviour of both the double-copy field and gauge parameters at null infinity. In Section \ref{sec:4} we analyse the asymptotic structure of the corresponding asymptotic charge. Finally, Section \ref{sec:5} contains our conclusions and discusses possible future developments.

\subsubsection*{\textbf{Conventions}}
\begin{itemize}
    \item Given a string of indices $\mu_0,\mu_1...\mu_{p}$ we collect them as $\mu[p+1]$, hence given a filed $T$ we have $$T_{\mu_0...\mu_p}\equiv T_{\mu[p+1]};$$
    \item We adopt the noation \[
\int_k
\equiv
\int \frac{d^Dk}{(2\pi)^D}
\theta(k^0)\delta(k^2)+\text{c.c.}
\]
through the paper for integrals with relativistic invariant measure. We use Greek indices to indicate space-time indices and Latin indices to indicate spatial indices on the $2p$-sphere. Moreover, indices $a$ and $b$ will be used as color indices;
\item We use mostly-plus signature. In order to discuss asymptotic symmetries at future null infinity of Minkowski
spacetime, we introduce retarded Bondi coordinates
\[
(u,r,z^i),
\qquad u:=t-r, \quad
i=1,\ldots,D_c-2=2p,
\]
The coordinates \(z^i\) parametrise the celestial sphere \(S^{D_c-2}=S^{2p}\) at
future null infinity. The Minkowski line element reads
\begin{equation}
ds^2
=
-du^2-2\,du\,dr
+
r^2\gamma_{ij}(z)\,dz^i dz^j ,
\qquad
i,j=1,\ldots,2p ,
\label{BondiMetric}
\end{equation}
where \(\gamma_{ij}\) is the metric on the unit $2p$-sphere.

With coordinates ordered as \((u,r,z^i)\), the metric and inverse metric are
\begin{equation}
g_{\mu\nu}
=
\begin{pmatrix}
-1 & -1 & 0\\
-1 & 0 & 0\\
0 & 0 & r^2\gamma_{ij}
\end{pmatrix},
\qquad
g^{\mu\nu}
=
\begin{pmatrix}
0 & -1 & 0\\
-1 & 1 & 0\\
0 & 0 & r^{-2}\gamma^{ij}
\end{pmatrix}.
\label{BondiMetricComponents}
\end{equation}
The non-vanishing Christoffel symbols are
\begin{equation}
\Gamma^i_{jr}
=
\Gamma^i_{rj}
=
\frac{1}{r}\delta^i_j ,
\qquad
\Gamma^u_{ij}
=
r\gamma_{ij},
\qquad
\Gamma^r_{ij}
=
-r\gamma_{ij},
\label{BondiChristoffelRadial}
\end{equation}
together with the Christoffel symbols intrinsic to the celestial sphere,
\begin{equation}
\Gamma^k_{ij}
=
\frac{1}{2}\gamma^{kl}
\left(
-\partial_l\gamma_{ij}
+
\partial_j\gamma_{li}
+
\partial_i\gamma_{jl}
\right).
\label{BondiChristoffelSphere}
\end{equation}
Here we assume the Levi-Civita connection, which exists and is unique by the
Levi-Civita theorem whenever the metric is non-degenerate.

Let us now introduce stereographic coordinates on \(S^{2p}\). We write
\[
\vec z=(z^1,\ldots,z^{2p})\in \mathbb R^{2p},
\qquad
|\vec z|^2=\delta_{ij}z^i z^j .
\]
The unit vector \(n^A(\vec z)\in S^{2p}\subset \mathbb R^{2p+1}\), with
\(A=1,\ldots,2p+1\), is
\begin{equation}
n^A(\vec z)
=
\left(
\frac{2z^1}{1+|\vec z|^2},
\ldots,
\frac{2z^{2p}}{1+|\vec z|^2},
\frac{1-|\vec z|^2}{1+|\vec z|^2}
\right),
\label{UnitVectorSphere}
\end{equation}
and it satisfies that
\begin{equation}
\delta_{AB}n^A n^B=1.
\end{equation}
Therefore the transformation from Bondi coordinates to Minkoswkian coordinates is
\begin{equation}
x^\mu
=
(t,x^A)
=
(u+r,\, r\,n^A(\vec z));
\label{BondiToMinkowskian}
\end{equation}
equivalently, introducing
\[
t^\mu=(1,0,\ldots,0),
\]
and the null vector
\begin{equation}
q^\mu(\vec z)
=
\frac12
\left(
1+|\vec z|^2,\,
2z^1,\ldots,2z^{2p},\,
1-|\vec z|^2
\right),
\label{qVector}
\end{equation}
we can write
\begin{equation}
x^\mu
=
u\,t^\mu
+
\frac{2r}{1+|\vec z|^2}\,
q^\mu(\vec z).
\label{BondiParametrisation}
\end{equation}
Indeed,
\begin{equation}
    \frac{2}{1+|\vec z|^2}q^\mu(\vec z)
=
(1,n^A(\vec z)),
\end{equation}
so that \eqref{BondiParametrisation} is equivalent to
\eqref{BondiToMinkowskian}.

With mostly-plus signature, \(q^\mu(\vec z)\) is null
\begin{equation}
q(\vec z)^2
=
-\frac14(1+|\vec z|^2)^2
+
\frac14
\left(
4|\vec z|^2+(1-|\vec z|^2)^2
\right)
=
0,
\label{qNull}
\end{equation}
and 
\begin{equation}
q(\vec z)\cdot q(\vec w)
=
-\frac12 |\vec z-\vec w|^2 .
\label{qDotq}
\end{equation}
The metric induced on the unit sphere is
\begin{equation}
\gamma_{ij}(\vec z)
=
\partial_i n^A\,\partial_j n^B\,\delta_{AB}
=
\frac{4}{(1+|\vec z|^2)^2}\,\delta_{ij};
\label{SphereMetricStereo}
\end{equation}

We also introduce Bondi-like coordinates in momentum space. For a momentum
\(k^\mu\), we write
\begin{equation}
k^\mu
=
m\,t^\mu
+
\omega\,q^\mu(\vec w),
\qquad
\vec w\in\mathbb R^{2p}.
\label{MomentumParametrisation}
\end{equation}
where $m:= k^0-|\Vec{k}|$ is the analog of the retarded time $u$ and $w^i$ are the angular components of the momentum. Moreover, $\omega$ is not the standard frequency but $\omega:=\frac{|\Vec{k}|}{q^0(\Vec{w})}$. Using
\eqref{BondiParametrisation} and \eqref{qDotq}, one finds
\begin{equation}
k\cdot x
=
-m u
-
\frac{2m r}{1+|\vec z|^2}q^0(\vec z)
-
\omega q^0(\vec w)u
-
\omega r\,\frac{|\vec w-\vec z|^2}{1+|\vec z|^2}.
\label{kdotxGeneral}
\end{equation}
In particular, on the light cone \(m=0\),
\begin{equation}
k\cdot x
=
-\omega q^0(\vec w)u
-
\omega r\,\frac{|\vec w-\vec z|^2}{1+|\vec z|^2}.
\label{kdotxOnShell}
\end{equation}
Moreover, with this choice of coordinates, the momentum-space line element reads
\begin{equation}
dk^2
=
-d\mu^2
-
(1+|\vec w|^2)\,d\mu\,d\omega
-
2\omega w_i\,d\mu\,dw^i
+
\omega^2\delta_{ij}\,dw^i dw^j,
\qquad
i,j=1,\ldots,2p;
\end{equation}
therefore the metric appearing in the angular \(\vec w\)-sector is simply
\(\delta_{ij}\). Hence the corresponding covariant derivative reduces to the
ordinary partial derivative \(\partial_i\), which simplifies computations. 

Finally, we recall how tensor components scale when converted from Minkowskian to
Bondi coordinates. Each angular index produces one additional power of \(r\) with respect to the
corresponding Minkowskian component. Therefore, if a \(p\)-form component has \(s\leq p\) angular indices, its
radiative fall-off in Bondi coordinates is
\begin{equation}
r^s\,
\mathcal O\!\left(r^{-(D-2)/2}\right)
=
\mathcal O\!\left(
r^{-\frac{D-2-2s}{2}}
\right).
\label{RadiativeBondiFalloff}
\end{equation}
For \(D=D_c=2p+2\), this becomes
\begin{equation}
r^s\,
\mathcal O(r^{-p})
=
\mathcal O(r^{-p+s}).
\label{RadiativeBondiFalloffMiddle}
\end{equation}
Similarly, for Coulombic fall-offs one finds
\begin{equation}
r^s\,
\mathcal O\!\left(r^{-(D-p-2)}\right)
=
\mathcal O\!\left(
r^{-(D-p-2-s)}
\right),
\label{CoulombBondiFalloff}
\end{equation}
and in \(D=D_c=2p+2\), this reduces to
\begin{equation}
r^s\,
\mathcal O(r^{-p})
=
\mathcal O(r^{-p+s}).
\label{CoulombBondiFalloffMiddle}
\end{equation}

For the double-copy field
\begin{equation}
    \mathfrak{DC}_{\mu[p];\nu[p]},
\end{equation}
we should apply this rule separately to the two sets of antisymmetric indices.
If \(s\) indices in the first block \(\mu[p]\) and \(\tilde s\) indices in the
second block \(\nu[p]\) are angular, then the Bondi component gains an overall
factor
\(
r^{s+\tilde s}.
\)
\end{itemize}
\newpage

\section{Setup}\label{sec:2}
In this Section we are going to briefly review $p$-form gauge theories \cite{Manzoni:2024tow,manzf,Esmaeili:2020eua} and we are going to generalize the convolutional double-copy construction used in \cite{Ferrero:2024lrm} to unveil double-copy supertranslations.

\subsection{$p$-form gauge theories}
The gauge-invariant dynamics of a $p$-form is described by the Lagrangian \cite{Henneaux:1986ht}
\begin{equation}
    \mathcal{L}=-\frac{1}{2(p+1)!}H_{\mu{[p+1]}}H^{\mu{[p+1]}}
    \label{lagrangian}
\end{equation}
where $H$ is the $(p+1)$-form field strength of the $p$-form gauge field $C$. The equations of motion, in coordinates, are
\begin{equation}
\partial_{\rho}H^{\rho\mu[p]}=0.
\end{equation}
The gauge transformation of the $p$-form is parametrized by a $(p-1)$-form $\epsilon$. Indeed, removing one box from the Young tableau of the $p$-form yields the Young tableau of a $(p-1)$-form. The gauge transformation, in coordinates, is then
\begin{equation}
    \delta C_{\mu{[p]}}=\partial_{[\mu_{1}}\epsilon_{\mu_{[p-1]}]};
    \label{gaugevar}
\end{equation}
This is the first level of the gauge-for-gauge redundancy typical of exotic gauge theories. Indeed, we can eliminate one box from the Young tableau of the $(p-1)$-form gauge parameter, obtaining a $(p-2)$-form that parametrizes the gauge transformation of $\epsilon$. These steps repeat until reaching a gauge-for-gauge level parametrized by a $0$-form, i.e. a scalar. 
\subsection{Convolutional double-copy for $p$-forms}

In this section we generalise the convolutional double-copy construction of
\cite{Anastasiou:2014qba,Ferrero:2024lrm} to the case of two $p$-form gauge fields. The aim is to identify both the natural double-copy
field and its decomposition into irreducible spacetime components; moreover we identify 

We consider two  $p$-form gauge fields
\begin{equation}
\begin{aligned}
    &C_p
=
\frac{1}{p!}
(C^a_{\mu[p]}X_a)
dx^{\mu_1}\wedge\cdots\wedge dx^{\mu_p}\in \Lambda^p(T^*M) \otimes \mathfrak{g},\\ 
&\widetilde C_p
=
\frac{1}{p!}
(\widetilde C^b_{\nu[p]}\widetilde X_b)
dx^{\nu_1}\wedge\cdots\wedge dx^{\nu_p}\in \Lambda^p(T^*M) \otimes \widetilde{\mathfrak{g}};
\end{aligned}
\end{equation}
where $a$ and $b$ represent color indices of two potentially different Lie algebras ${\mathfrak{g}}$ and $\widetilde{\mathfrak{g}}$. Their gauge transformations are
\begin{equation}
\begin{aligned}
&\delta C_p=d\epsilon_{p-1},
\quad \delta(C_{\mu[p]}^a)=\partial_{[\mu_1}\epsilon_{\mu[p-1]]}^a;\\
&\delta \widetilde C_p=d\widetilde\epsilon_{p-1} \quad \delta(\widetilde C_{\nu[p]}^b)=\partial_{[\nu_1}\widetilde \epsilon_{\nu[p]]}^b,
\end{aligned}
\end{equation}
and their corresponding field strengths are
\begin{equation}
\begin{aligned}
&H_{p+1}=dC_{p},
\quad H_{\mu[p+1]}^a=\partial_{[\mu_0}C_{\mu[p]]}^a;\\
&\widetilde H_{p+1}=d\widetilde C_{p} \quad \widetilde H_{\nu[p+1]}^b=\partial_{[\nu_0}\widetilde C_{\nu[p]]}^b,
\end{aligned}
\end{equation}

As in the convolutional double-copy \cite{Anastasiou:2014qba,Ferrero:2024lrm}, we introduce a biadjoint spectator scalar
\(
\Phi_{aa'}
\)
and its convolutional inverse
\(
\Phi^{-1}_{aa'},
\)
defined by the relation
\begin{equation}
(\Phi_{aa'}\circ \Phi^{-1}_{bb'})(x)
=
\delta_{ab}\delta_{a'b'}\delta^{(D_c)}(x).
\end{equation}
where the spacetime convolution is defined by
\begin{equation}
(f\circ g)(x)
:=
\int d^{D_c} y\, f(y)g(x-y).
\end{equation}

We define the double-copy field components as
\begin{equation}\label{DCfield}
\mathfrak{DC}_{\mu[p]\,;\,\nu[p]}
:=
C^a_{\mu[p]}
\circ
\Phi^{-1}_{ab}
\circ
\widetilde C^b_{\nu[p]};
\end{equation}
that are not $2p$-form components; rather, they have to be packaged into a bi-form,
\begin{equation}
\begin{aligned}
\mathfrak{DC}_{p,p}:&=C_p \circ \Phi^{-1}\circ \widetilde C_p=\\
&=\frac{1}{p!^2}[C^a_{\mu[p]}
\circ
\Phi^{-1}_{ab}
\circ
\widetilde C^b_{\nu[p]}](
dx^{\mu_1}\wedge\cdots\wedge dx^{\mu_p}) \otimes (
dx^{\nu_1}\wedge\cdots\wedge dx^{\nu_p}),
\end{aligned}
\end{equation}
with two independent antisymmetric blocks of indices.

The gauge variation of the double-copy field components is
\begin{equation}\label{eq:gaugedc}
\delta \mathfrak{DC}_{\mu[p]\,;\,\nu[p]}
=
\partial^{(1)}_{[\mu_1}\alpha_{\mu[p-1]] \, ; \, \nu[p]}
+
\partial^{(2)}_{[\nu_1}\alpha_{\mu[p] \, ; \, \nu[p-1]]},
\end{equation}
where
\begin{equation}\label{eq:pargauge}
\begin{aligned}
&\alpha_{p-1,p}
:=
\epsilon_{p-1}\circ\Phi^{-1}\circ\widetilde C_p, \quad \alpha_{\mu[p-1] \, ; \, \nu[p]}:= \epsilon_{\mu[p-1]}^a \circ \Phi^{-1}_{ab} \circ \widetilde C_{\nu[p]}^b;\\
&\widetilde\alpha_{p,p-1}:=C_p\circ\Phi^{-1}\circ\widetilde\epsilon_{p-1}, \quad \alpha_{\mu[p] \, ; \, \nu[p-1]}:= C_{\mu[p]}^a \circ \Phi^{-1}_{ab} \circ \widetilde\epsilon_{\nu[p-1]}^b;
\end{aligned}
\end{equation}
and the apexes \((1)\) and \((2)\) stands for the antisymmetrization with respect the first or the second block of indices. 

We now discuss the field content of \(\mathfrak{DC}_{p,p}\). For general \(p\), the analogous decomposition is the decomposition of
\(
\Lambda^p(T^*M)\otimes \Lambda^p(T^*M)
\)
under the exchange of the two antisymmetric families and under traces. First,
one separates the symmetric and antisymmetric parts with respect to the exchange
of the two blocks:
\begin{equation}
\begin{aligned}
&\mathfrak{DC}^{+}_{\mu[p];\nu[p]}
=
\frac{1}{2}
\left(
\mathfrak{DC}_{\mu[p];\nu[p]}
+
\mathfrak{DC}_{\nu[p];\mu[p]}
\right);\\
&\mathfrak{DC}^{-}_{\mu[p];\nu[p]}
=
\frac{1}{2}
\left(
\mathfrak{DC}_{\mu[p];\nu[p]}
-
\mathfrak{DC}_{\nu[p];\mu[p]}
\right).
\end{aligned}
\end{equation}
The component \(\mathfrak{DC}^+\) is the higher-form analogue of the symmetric part of the decomposition of \cite{Ferrero:2024lrm} while \(\mathfrak{DC}^-\) is the higher-form analogue of the antisymmetric
part. However, for \(p>1\), these components are still reducible. Indeed, each
of them contains several irreducible tensor fields with different Young symmetries. The general decomposition is obtained by decomposing the tensor product
\(
\Lambda^p(T^*M)\otimes \Lambda^p(T^*M)
\)
into irreducible representations of \(\mathrm{GL}(D_c)\). Equivalently, we decompose the
product of two columns of height \(p\). The result is
\begin{equation}
    \Lambda^p (T^*M)\otimes \Lambda^p (T^*M)
\simeq\bigoplus_{r=0}^{p}
\mathbb S_{(p+r,p-r)}(T^*M).
\end{equation}
Therefore the double-copy of two $p$-forms naturally generates a tower of
mixed-symmetry fields with two-column Young symmetry. More explicitly, the resulting multiplet contains the fields
\begin{equation}\label{decy}
(2p),
\qquad
(2p-1,1),
\qquad
(2p-2,2),
\qquad
\dots,
\qquad
(p,p).
\end{equation}
The first component is a $2p$-form, while the last one is a rectangular
two-column field generalising the linearised Riemann tensor structure.\\
For example, for \(p=1\),
\begin{equation}
(1)\otimes(1)
\simeq
(2)\oplus(1,1).
\end{equation}
These correspond respectively to a two-form and to a symmetric rank-two
tensor.\\
For \(p=2\),
\begin{equation}
(2)\otimes(2)
\simeq
(4)\oplus(3,1)\oplus(2,2);
\end{equation}
these correspond respectively to a four-form, a hook-type mixed-symmetry
field and a Riemann-type tensor
\begin{equation}
\yng(1,1,1,1),
\qquad
\yng(2,1,1),
\qquad
\yng(2,2).
\end{equation}\\
For \(p=3\),
\begin{equation}
(3)\otimes(3)
\simeq
(6)\oplus(5,1)\oplus(4,2)\oplus(3,3).
\end{equation}
Therefore the double-copy multiplet contains a six-form together with
increasingly non-trivial mixed-symmetry fields.
When a spacetime metric $\eta_{\rho \sigma}$ is introduced, the above \(\mathrm{GL}(D_c)\) decomposition must be
further refined into irreducible \(\mathrm{O}(D_c-1,1)\) components by subtracting traces. This is the higher-form analogue of separating the scalar trace from the symmetric rank-two tensor in the \(p=1\) case. Hence the trace sector of
\(\mathfrak{DC}_{p,p}\) contains lower-rank bi-forms obtained by contracting one index in
the first block with one index in the second block:
\begin{equation}
    \mathrm{Tr}(\mathfrak{DC}_{\mu[p];\nu[p]}):
=
\eta^{\rho\sigma}
\mathfrak{DC}_{\rho\mu[p-1];\sigma\nu[p-1]}.
\end{equation}
In particular, successive contractions between indices belonging
to different columns generate lower-rank trace descendants:
\begin{equation}
    (p,p)
\rightarrow
(p-1,p-1)
\rightarrow
\dots
\rightarrow
(0).
\end{equation}
The last object is a scalar, generalising the trace scalar in the usual rank-two double-copy. Thus the double-copy of two $p$-forms does not produce a single field. It produces a multiplet of antisymmetric and mixed-symmetry fields, organised by representation theory. Schematically,
\[
C_p\otimes \widetilde C_p
\quad
\longrightarrow
\quad
\left\{
\text{$2p$-form},
\text{mixed-symmetry fields},
\text{trace descendants},
\text{scalar}
\right\}.
\]
Let us note an interesting point. In the double-copy multiplet appears always the field carrying representation $(2p-1,1)$ but since we are in $D_c=2p+2$ and $D_c-2-(2p-1)=2p+2-2-2p+1=1$ the field $\phi$ associated to $(2p-1,1)$ is a Curtright-like field, in the sense that it is a dual of the graviton. Therefore in every dimension $D_c=2p+2$ for a fixed $p$, the double-copy field $\mathfrak{DC}_{p,p}$ contains on-shell gravitation degrees of freedom\footnote{In $D_c=4$ so $p=1$ it contains exactly the graviton field while in $D_c=2p+2$ with $p>1$ it contains the Curtright dual graviton.}.

A gauge invariant dynamics for the double-copy field is given by the lagrangian
\begin{equation}\label{eq:lag}
    \mathcal L
=
\frac{1}{2\,p!^2}
\mathfrak{DC}^{\mu[p];\nu[p]}
\left(
\square \mathfrak{DC}_{\mu[p];\nu[p]}
-
p\,\partial^{(1)}_{[\mu_1}\partial^\rho
\mathfrak{DC}_{\rho\mu_2\cdots\mu_p];\nu[p]}
-
p\,\partial^{(2)}_{[\nu_1}\partial^\rho
\mathfrak{DC}_{\mu[p];\rho\nu_2\cdots\nu_p]}
\right),
\end{equation}
provided that 
\begin{equation}
\partial^\rho
\alpha_{\mu[p-1];\rho\nu[p-1]}
+
\partial^\rho
\widetilde\alpha_{\rho\mu[p-1];\nu[p-1]}
=
0.
\end{equation}
The lagrangian \eqref{eq:lag} can be rewritten as $
\mathcal L
=
\frac{1}{2\,p!^2}
\mathfrak{DC}^{\mu[p];\nu[p]}
\mathcal O_{\mu[p];\nu[p]|\rho[p];\sigma[p]}
\mathfrak{DC}^{\rho[p];\sigma[p]} ,
$ where 
\begin{equation}
\begin{aligned}
\mathcal O_{\mu[p];\nu[p]|\rho[p];\sigma[p]}
:=
&+\eta_{\mu[p]\rho[p]}\,
\eta_{\nu[p]\sigma[p]}\,
\Box
-
p\,
\eta_{\mu[p]\rho[p]}\,
\eta_{\nu[p-1]\sigma[p-1]}\,
\partial_{\nu_p}\partial_{\sigma_p}
+\\
&-
p\,
\eta_{\nu[p]\sigma[p]}\,
\eta_{\mu[p-1]\rho[p-1]}\,
\partial_{\mu_p}\partial_{\rho_p},
\end{aligned}
\end{equation}
and encodes the free propagation of the double-copy multiplet. In Appendix \ref{App:comm} we show that the kinetic operator $\mathfrak{O}$ commutes with Young projectors in Lorentz gauge; therefore the lagrangian can be split into the sum of different contributions, each of them containing an irreducible field of the entire double-copy multiplet. Hence, is reasonable to study asymptotic charges separately for each irreducible field.

As we saw above, the irreducible components of the double-copy field are obtained by decomposing
the bi-form \(\mathfrak{DC}_{p,p}\) into Young-projected tensors,
\[
\mathfrak{DC}_{\mu[p];\nu[p]}
\quad \longrightarrow \quad
\Phi^{(s)}_{\rho[2p-s],\sigma[s]},
\qquad
s=0,\ldots,p ,
\]
where
\[
\Phi^{(s)}_{\rho[2p-s],\sigma[s]}
:=
\mathbb P_{(2p-s,s)}\mathfrak{DC}_{\mu[p];\nu[p]} .
\]
Here \(\mathbb P_{(2p-s,s)}\) denotes the Young projector onto the two-column
irreducible representation \((2p-s,s)\). Following \cite{Manzoni:2024tow,Manzoni:2025zmi,Manzoni:2026skv} we define a bi-form partial field strength
\begin{equation}
\mathfrak{H}_{\mu[2p+1-s];\nu[s]}:=\partial_{[\rho}\mathfrak{DC}_{\mu[p]];\nu[p]}
\end{equation}
that is motivated by the fact that once we take the Young projections on the $(2p+1)$-form and $(2p1,1)$-hook field sector, this object is exactly the $(2p+1)$-form field strength and the $(2p,1)$ partial field strength that generalize that in \cite{Manzoni:2026skv} since in general
\begin{equation}
\mathfrak{P}_{(s)}\mathfrak{H}_{\mu[2p+1-s];\nu[s]}:=\mathbb P_{(2p+1-s,s)}
\left(\mathfrak{H}_{\mu[2p+1-s];\nu[s]}
\right)
\equiv
\partial_{[\rho}
\left(\Phi^{(s)}_{\rho[2p-s],\sigma[s]}
\right).
\end{equation}
Indeed, the curl adds one antisymmetrized index to
the first family and it maps the Young sector \((2p-t,t)\) into the Young sector
\((2p+1-t,t)\) for every $t$; hence the curl of $\Phi^{(s)}_{\rho[2p-t],\sigma[t]}$ already
belongs to the correct Young sector $(2p+1-t,t)$ and by applying $\mathbb P_{(2p+1-s,s)}$ all but the $s=t$ projections are annihilated. Equivalently, the statement is the commutativity of the following diagram:
\begin{equation}
\begin{tikzcd}[column sep=large,row sep=large]
\Lambda^p\otimes \Lambda^p
\arrow[r,"\text{curl}"]
\arrow[d,"\mathbb P_{(2p-s,s)}"']
&
\Lambda^{p+1}\otimes \Lambda^p
\arrow[d,"\mathbb P_{(2p+1-s,s)}"]
\\
{(2p-s,s)}
\arrow[r,"\text{curl}"']
&
{(2p+1-s,s)}
\end{tikzcd}
\end{equation}

The gauge variation of the unprojected double-copy field is given by \eqref{eq:gaugedc} and for each irreducible component \(s=1,\ldots,p\), of the double-copy multiplet we have the gauge transformation of the field
\(\Phi^{(s)}_{\rho[2p-s],\sigma[s]}\) 
\begin{equation}
    \delta \Phi^{(s)}_{\rho[2p-s],\sigma[s]}
=
\mathbb P_{(2p-s,s)}(\partial^{(1)}_{[\mu_1}\alpha_{\mu[p-1]] ;  \nu[p]}
+
\partial^{(2)}_{[\nu_1}\widetilde \alpha_{\mu[p] ; \nu[p-1]]},)
\end{equation}
The application of the Young projector produces linear combination of double-copy gauge parameters $\alpha_{\mu[p-1]];\nu[p]}$ and $\widetilde \alpha_{\mu[p] ; \nu[p-1]]}$ that organized in such a way as to bring out the gauge parameters of the corresponding field. We note that since these are linear combination, once the leading order of the double-copy gauge parameters is fixed, the same holds for the gauge parameters of the corresponding Young projected field. Let us now give two examples of how gauge parameters emerge directly form the Young projection:
\begin{itemize}
    \item \subsubsection*{$p=1$ case}
For \(p=1\), the double-copy field is
\(
\mathfrak{DC}_{\mu;\nu}
\)
and its gauge variation is
\(
\delta \mathfrak{DC}_{\mu;\nu}
=
\partial_\mu \alpha_\nu
+
\partial_\nu \widetilde\alpha_\mu .
\)
Moreover, the tensor product decomposes as
\begin{equation}
  (1)\otimes (1)
\simeq
(2,0)\oplus(1,1),  
\end{equation}
where \((2,0)\) is the antisymmetric 2-form component and \((1,1)\) is the
symmetric tensor component.

The antisymmetric component is
\begin{equation}
    \Phi^{(0)}_{\rho_1\rho_2}
:=
\mathbb P_{(2,0)}
\mathfrak{DC}_{\mu;\nu};
\end{equation}
therefore
\begin{equation}
    \delta \Phi^{(0)}_{\rho_1\rho_2}
=
\mathbb P_{(2,0)}
\left(
\partial_\mu \alpha_\nu
+
\partial_\nu \widetilde\alpha_\mu
\right).
\end{equation}
Antisymmetrizing over \(\rho_1,\rho_2\), we get
\begin{equation}
    \delta \Phi^{(0)}_{\rho_1\rho_2}
=
\partial_{[\rho_1}\alpha_{\rho_2]}
-
\partial_{[\rho_1}\widetilde\alpha_{\rho_2]} .
\end{equation}
Therefore the natural 1-form parameter is
\begin{equation}
    \Omega_\rho
:=
\alpha_\rho-\widetilde\alpha_\rho,
\end{equation}
such that
\begin{equation}
    \delta \Phi^{(0)}_{\rho_1\rho_2}
=\mathbb P_{(2,0)}
(\partial_{\rho_1}\Omega_{\rho_2}) .
\end{equation}

The symmetric component is
\begin{equation}
    \Phi^{(1)}_{\rho_1,\rho_2}
=
\mathbb P_{(1,1)}
\mathfrak{DC}_{\mu;\nu},
\end{equation}
and its gauge variation is
\begin{equation}
    \delta \Phi^{(1)}_{\rho_1,\rho_2}
=
\mathbb P_{(1,1)}
\left(
\partial_\mu \alpha_\nu
+
\partial_\nu \widetilde\alpha_\mu
\right).
\end{equation}
Symmetrizing over the two indices gives
\begin{equation}
    \delta \Phi^{(1)}_{\rho_1,\rho_2}
=
\partial_{(\rho_1}\alpha_{\rho_2)}
+
\partial_{(\rho_1}\widetilde\alpha_{\rho_2)}.
\end{equation}
Thus the natural vector parameter is
\begin{equation}
    \Xi_\rho
:=
\alpha_\rho+\widetilde\alpha_\rho,
\end{equation}
such that
\begin{equation}
    \delta \Phi^{(1)}_{\rho_1,\rho_2}
=
\mathbb P_{(1,1)}(\partial_{\rho_1}\Xi_{\rho_2}).
\end{equation}
    \item\subsubsection*{$p=2$ case}

For \(p=2\), the double-copy field is
\(
\mathfrak{DC}_{\mu_1\mu_2;\nu_1\nu_2}
\)
and its gauge variation is
\(
\delta \mathfrak{DC}_{\mu_1\mu_2;\nu_1\nu_2}
=
\partial_{[\mu_1}\alpha_{\mu_2];\nu_1\nu_2}
+
\partial_{[\nu_1}\widetilde\alpha_{\mu_1\mu_2;\nu_2]} ,
\)
The decomposition of the bi-form representation is
\begin{equation}
    (2)\otimes (2)
\simeq
(4,0)\oplus (3,1)\oplus (2,2).
\end{equation}

The completely antisymmetric component is
\begin{equation}
    \Phi^{(0)}_{\rho_1\rho_2\rho_3\rho_4}:=\mathbb P_{(4,0)}\mathfrak{DC}_{\mu_1\mu_2;\nu_1\nu_2};
\end{equation}
therefore
\begin{equation}
    \delta \Phi^{(0)}_{\rho_1\rho_2\rho_3\rho_4}
=
\mathbb P_{(4,0)}
\left(
\partial_{[\mu_1}\alpha_{\mu_2];\nu_1\nu_2}
+
\partial_{[\nu_1}\widetilde\alpha_{\mu_1\mu_2;\nu_2]}
\right).
\end{equation}
Antisymmetrizing over all four indices gives
\begin{equation}
  \delta \Phi^{(0)}_{\rho_1\rho_2\rho_3\rho_4}
=
\partial_{[\rho_1}\alpha_{\rho_2;\rho_3\rho_4]}
+
\partial_{[\rho_1}\widetilde\alpha_{\rho_2\rho_3;\rho_4]} .  
\end{equation}
Hence we define the 3-form parameter
\begin{equation}
  \Omega_{\rho_1\rho_2\rho_3}
:=
\alpha_{[\rho_1;\rho_2\rho_3]}
+
\widetilde\alpha_{[\rho_1\rho_2;\rho_3]},  
\end{equation}
such that
\begin{equation}
    \delta \Phi^{(0)}_{\rho_1\rho_2\rho_3\rho_4}
=\mathbb P_{(4,0)}(
\partial_{\rho_1}
\Omega_{\rho_2\rho_3\rho_4}).
\end{equation}

Next, consider the hook component \((3,1)\). We write it as
\begin{equation}
    \Phi^{(1)}_{\rho_1\rho_2\rho_3,\sigma}
=
\Phi^{(1)}_{[\rho_1\rho_2\rho_3],\sigma},
\quad
\Phi^{(1)}_{[\rho_1\rho_2\rho_3,\sigma]}=0 .
\end{equation}
where
\begin{equation}
    \Phi^{(1)}_{\rho_1\rho_2\rho_3\rho_4}:=\mathbb P_{(3,1)}\mathfrak{DC}_{\mu_1\mu_2;\nu_1\nu_2};
\end{equation}
hence
\begin{equation}
    \delta\Phi^{(1)}_{\rho_1\rho_2\rho_3,\sigma}
=
\mathbb P_{(3,1)}
\left(
\partial_{[\mu_1}\alpha_{\mu_2];\nu_1\nu_2}
+
\partial_{[\nu_1}\widetilde\alpha_{\mu_1\mu_2;\nu_2]}
\right).
\end{equation}
A convenient way to represent this projection is to antisymmetrize over
three indices and subtract the completely antisymmetric part. Thus

\begin{equation}
    \begin{aligned}
\delta\Phi^{(1)}_{\rho_1\rho_2\rho_3,\sigma}
=
&
+\partial_{[\rho_1}
\alpha_{\rho_2;\rho_3]\sigma}
-\partial_{\sigma}
\widetilde\alpha_{[\rho_1\rho_2;\rho_3]}-
\partial_{[\rho_1}
\alpha_{\rho_2;\rho_3\sigma]}
\\
&
+
\partial_{[\rho_1}
\widetilde\alpha_{\rho_2\rho_3];\sigma}
-
\partial_{\sigma}\alpha_{[\rho_1\rho_2;\rho_3]}
-
\partial_{[\rho_1}
\widetilde\alpha_{\rho_2\rho_3;\sigma]} .
\end{aligned}
\end{equation}
We can define
\begin{equation}
    \Lambda_{\rho_1\rho_2,\sigma}
:=
\alpha_{\sigma;\rho_1\rho_2}
-
\alpha_{[\sigma;\rho_1\rho_2]}+\widetilde \alpha_{\sigma;\rho_1\rho_2}
-
\widetilde \alpha_{[\sigma;\rho_1\rho_2]}, \quad \Omega_{\rho_1\rho_2\rho_3}
:=
\alpha_{[\rho_1\rho_2;\rho_3]}+\widetilde\alpha_{[\rho_1\rho_2;\rho_3]} .
\end{equation}
The first parameter is a hook, whereas the second parameter is a three-form. Hence
\begin{equation}
\delta\Phi^{(1)}_{\rho_1\rho_2\rho_3,\sigma}
=
\mathbb P_{(3,1)}
\left(
\partial_{\rho_1}
\Lambda_{\rho_2\rho_3,\sigma}
+
\partial_{\sigma}
\Omega_{\rho_1\rho_2\rho_3}
\right).
\end{equation}

Finally, consider the \((2,2)\) component. It obeys
\begin{equation}
    \Phi^{(2)}_{\rho_1\rho_2,\sigma_1\sigma_2}
=
\Phi^{(2)}_{[\rho_1\rho_2],[\sigma_1\sigma_2]}, \quad 
\Phi^{(2)}_{\rho_1\rho_2,\sigma_1\sigma_2}
=
\Phi^{(2)}_{\sigma_1\sigma_2,\rho_1\rho_2}, \quad \Phi^{(2)}_{[\rho_1\rho_2,\sigma_1\sigma_2]}=0 
\end{equation}
where 
\begin{equation}
    \Phi^{(2)}_{\rho_1\rho_2\rho_3\rho_4}:=\mathbb P_{(2,2)}\mathfrak{DC}_{\mu_1\mu_2;\nu_1\nu_2}.
\end{equation}
Therefore
\begin{equation}
    \delta\Phi^{(2)}_{\rho_1\rho_2,\sigma_1\sigma_2}
=
\mathbb P_{(2,2)}
\left(
\partial_{[\mu_1}\alpha_{\mu_2];\nu_1\nu_2}
+
\partial_{[\nu_1}\widetilde\alpha_{\mu_1\mu_2;\nu_2]}
\right).
\end{equation}
Explicitly, the \((2,2)\) projector symmetrizes under exchange of the two
antisymmetric blocks and subtracts the fully antisymmetric component
\begin{equation}
\begin{aligned}
\delta\Phi^{(2)}_{\rho_1\rho_2,\sigma_1\sigma_2}
=
&+\frac12\Big[
\partial_{[\rho_1}
\alpha_{\rho_2];\sigma_1\sigma_2}
+
\partial_{[\sigma_1}
\widetilde\alpha_{\rho_1\rho_2;\sigma_2]}+
\partial_{[\sigma_1}
\alpha_{\sigma_2];\rho_1\rho_2}
+
\partial_{[\rho_1}
\widetilde\alpha_{\sigma_1\sigma_2;\rho_2]}
\Big]
\\
&
-
\partial_{[\rho_1}
\alpha_{\rho_2;\sigma_1\sigma_2]}
-
\partial_{[\rho_1}
\widetilde\alpha_{\rho_2\sigma_1;\sigma_2]} .
\end{aligned}
\end{equation}
The three-form components of
\(\alpha_{\mu;\nu_1\nu_2}\) and
\(\widetilde\alpha_{\mu_1\mu_2;\nu}\) drop out of the
\((2,2)\) projection. What remains is the derivative of a single (2,1)
hook parameter defined as
\begin{equation}
    \Xi_{\rho_1\rho_2,\sigma}
:=
\left(
\alpha_{\sigma;\rho_1\rho_2}
-
\alpha_{[\sigma;\rho_1\rho_2]}
\right)
+
\left(
\widetilde\alpha_{\rho_1\rho_2;\sigma}
-
\widetilde\alpha_{[\rho_1\rho_2;\sigma]}
\right).
\end{equation}
Therefore the \((2,2)\) variation can be written as
\begin{equation}
    \delta\Phi^{(2)}_{\rho_1\rho_2,\sigma_1\sigma_2}
=
\mathbb P_{(2,2)}
\left(
\partial_{\rho_1}
\Xi_{\rho_2,\sigma_1\sigma_2}
\right).
\end{equation}
\item \subsubsection*{general $p$ case} 
For \(0\leq s\leq p-1\), removing one box from the first column of
\((2p-s,s)\) gives the Young diagram
\(
(2p-s-1,s).
\)
The corresponding gauge parameter is
\begin{equation}
\Lambda_{\rho[2p-s-1],\sigma[s]}
:=
\mathbb P_{(2p-s-1,s)}
\left(
\alpha_{\mu[p-1];\nu[p]}
+
(-1)^{p-s}
{\widetilde{\alpha}}_{\mu[p];\nu[p-1]}
\right).
\end{equation}
This parameter exists only for \(s=0,\ldots,p-1\). For \(s=0\), the irreducible field is the completely antisymmetric
\(2p\)-form; hence there is only one gauge parameter, namely a \((2p-1)\)-form,
\(
\Omega_{\rho[2p-1]}
:=
\Lambda_{\rho[2p-1]} .
\)

For \(1\leq s\leq p\), removing one box from the second column of
\((2p-s,s)\) gives the Young diagram
\(
(2p-s,s-1).
\)
The corresponding gauge parameter is
\begin{equation}
    \Xi_{\rho[2p-s],\sigma[s-1]}
:=
\mathbb P_{(2p-s,s-1)}
\left(
\alpha_{\mu[p-1];\nu[p]}
+
(-1)^{p-s}
{\widetilde{\alpha}}_{\mu[p];\nu[p-1]}
\right).
\end{equation}
This parameter exists only for \(s=1,\ldots,p\). For \(s=p\), the irreducible field has symmetry that generalizes that of the window field (the graviton if $p=1$) and there is only one allowed gauge parameter, of Young type \((p,p-1)\).
\end{itemize}

\section{Null infinity behaviour of the double-copy  field and parameters}\label{sec:3}
In this section we consider the expansion of the fields involved in the double-copy construction at
null infinity. In particular, we assume a given fall-oﬀ behaviour for the single-copy
fields and work out the implications for $\mathfrak{DC}_{p,p}$. Moreover, we also perform the analysis of the behaviour of the double-copy gauge parameters at null infinity.

\subsection{Null infinity behaviour of the double-copy field}
We now analyse the asymptotic behaviour of the double-copy field
\begin{equation}
\mathfrak{DC}_{\mu[p];\nu[p]}
=
C^a_{\mu[p]}\circ \Phi^{-1}_{ab}\circ \widetilde C^b_{\nu[p]}
\end{equation}
at future null infinity. Since we are working in the critical dimension
\(
D_c=2p+2,
\)
the celestial sphere has dimension is
\(
D_c-2=2p.
\)
We impose Lorenz gauge on the two single-copy \(p\)-form fields,
\begin{equation}
\partial^{\rho} C^a_{\rho \mu[p-1]}=0,
\qquad
\partial^{\rho} \widetilde C^b_{\rho \nu[p-1]}=0,
\end{equation}
and assume that the spectator scalar also satisfies the free wave equation; thus
\begin{equation}
\square C^a_{\mu[p]}=0,
\qquad
\square \widetilde C^b_{\nu[p]}=0,
\qquad
\square \Phi_{ab}=0.
\end{equation}
The double-copy field then obeys
\begin{equation}
\square \mathfrak{DC}_{\mu[p];\nu[p]}=0,
\end{equation}
together with the double Lorenz gauge conditions
\begin{equation}\label{peppe}
\partial^{\rho}\mathfrak{DC}_{\rho\mu[p-1];\nu[p]}=0,
\qquad
\partial^{\rho}\mathfrak{DC}_{\mu[p];\rho\nu[p-1]}=0.
\end{equation}
as shown in Appendix \ref{App:eqlg}.

We expand the single-copy fields in on-shell modes as
\begin{equation}\label{eq:3.6}
\begin{aligned}
C^a_{\mu[p]}(x)
=
\int_k
e^{ik\cdot x}
c^{a}_I&(k)\,
\varepsilon^I_{\mu[p]}(k), \quad \widetilde C^b_{\nu[p]}(x)
=
\int_k
e^{ik\cdot x}
\widetilde c^{b}_J(k)\,
\widetilde\varepsilon^J_{\nu[p]}(k),\\
&\Phi_{ab}(x)
=
\int_k
e^{ik\cdot x}
\phi_{ab}(k).
\end{aligned}
\end{equation}
where \(I,J\) label transverse polarisation \(p\)-forms. Analogously, the double-copy field has the corresponding mode expansion
\begin{equation}\label{DCfou}
\mathfrak{DC}_{\mu[p];\nu[p]}(x)
=
\int_k
e^{ik\cdot x}
\mathfrak{dc}_{IJ}(k)\,
\varepsilon^{IJ}_{\mu[p];\nu[p]}(k);
\end{equation}
however, by taking Fourier transform of \eqref{DCfield} we use the fact that convolutions become ordinary products in momentum space. Hence
\begin{equation}
\mathcal F\!\left[
\mathfrak{DC}_{\mu[p]\,;\,\nu[p]}
\right](k)
=
\mathcal F\!\left[C^a_{\mu[p]}\right](k)\,
\mathcal F\!\left[\Phi^{-1}_{ab}\right](k)\,
\mathcal F\!\left[\widetilde C^b_{\nu[p]}\right](k),
\end{equation}
and using the on-shell mode expansions \eqref{eq:3.6} we get
\begin{equation}
\mathcal F\!\left[C^a_{\mu[p]}\right](k)
=
c^a_I(k)\,
\varepsilon^I_{\mu[p]}(k),
\qquad
\mathcal F\!\left[\widetilde C^b_{\nu[p]}\right](k)
=
\widetilde c^b_J(k)\,
\widetilde\varepsilon^J_{\nu[p]}(k).
\end{equation}
Moreover, since \(\Phi^{-1}_{ab}\) is the convolutional inverse of the biadjoint scalar
\(\Phi_{ab}\), in momentum space it is the matrix inverse of \(\phi_{ab}(k)\), namely
\(
\phi_{ac}(k)\,
\phi^{-1}_{cb}(k)
=
\delta_{ab},
\) so
\(
\mathcal F\!\left[\Phi^{-1}_{ab}\right](k)
=
\phi^{-1}_{ab}(k).
\)
Substituting these expressions, we find
\begin{equation}
\mathcal F\!\left[
\mathfrak{DC}_{\mu[p];\nu[p]}
\right](k)
=
c^a_I(k)\,
\phi^{-1}_{ab}(k)\,
\widetilde c^b_J(k)\,
\varepsilon^I_{\mu[p]}(k)\,
\widetilde\varepsilon^J_{\nu[p]}(k).
\end{equation}
By comparison with \eqref{DCfou}, we identify
\begin{equation}\label{relcoef}
\mathfrak{dc}_{IJ}(k)
=
c^a_I(k)\,
\phi^{-1}_{ab}(k)\,
\widetilde c^b_J(k), \quad \varepsilon^{IJ}_{\mu[p];\nu[p]}(k)
=
\varepsilon^I_{\mu[p]}(k)\,
\widetilde\varepsilon^J_{\nu[p]}(k)
\end{equation}

From now on, we suppress color indexes.  We introduce Bondi coordinates both for space-time and momentum space coordinates
\begin{equation}\label{bondiebondilike}
\begin{aligned}
&x^\mu
=
u\,t^\mu
+
\frac{2r}{1+|\vec z|^2}q^\mu(\vec z),\\
&k^\mu=m\,t^{\mu}+\omega q^\mu(\vec w),
\end{aligned}
\end{equation}
Therefore, by changing variables (see Appendix \ref{App:calc1} for the full computation)
\begin{equation}\label{exdcf}
\begin{aligned}
   \mathfrak{DC}_{\mu[p];\nu[p]}
=&
\int_0^\infty d\omega\frac{\omega^{2p-1}}{2}
\int d^{2p}\vec w
e^{-i\omega \big(q^0(\vec w)u+r\frac{|\vec w-\vec z|^2}{1+|\vec z|^2}\big)}
\mathfrak{dc}_{IJ}(\omega q(\vec w))
\varepsilon^I_{\mu[p]}(q(\vec w))
\widetilde\varepsilon^J_{\nu[p]}(q(\vec w))\\
&+\text{c.c.} 
\end{aligned}
\end{equation}
The $r \rightarrow \infty$ behaviour is dominated by saddle point approximation, i.e. regions where $\omega r\frac{|\vec w-\vec z|^2}{1+|\vec z|^2} \sim \mathcal{O}(1)$. These are two regions: 
\begin{itemize}
    \item \textbf{Collinear region.} The collinear region is where
\begin{equation}
  |\vec w-\vec z|^2\sim \frac1r; 
\end{equation} 
We set
\[
\vec w=\vec z+\frac{\vec s}{\sqrt r}, \quad \Vec{s} \sim \mathcal{O}(1) \quad \Rightarrow
\quad
d^{2p}\vec w=r^{-p/2}d^{2p}\vec s.
\]
At leading order, expanding around $\Vec{z}$ we have
\begin{align*}
&q^0(\vec w)=q^0(\vec z)+\mathcal{O}(r^{-1/2}),\\
&\varepsilon^I_{\mu[p]}(q(\vec w))
\widetilde\varepsilon^J_{\nu[p]}(q(\vec w))
=
\varepsilon^I_{\mu[p]}(q(\vec z))
\widetilde\varepsilon^J_{\nu[p]}(q(\vec z))
+
\mathcal{O}(r^{-1/2}),\\
&\mathfrak{dc}_{IJ}(\omega q(\vec w))=\mathfrak{dc}_{IJ}(\omega q(\vec z))+\mathcal{O}(r^{-1/2}).
\end{align*}
Thus from \eqref{exdcf} we get
\begin{equation*}
\begin{aligned}
\mathfrak{DC}^{\rm col}_{\mu[p];\nu[p]}
\sim
&\frac{K^{\text{col}}(\Vec{z})}{r^p}
\int_0^\infty d\omega\,\frac{\omega^{p-1}}{2}
e^{-i\omega q^0(\vec z)u}
\mathfrak{dc}_{IJ}(\omega q(\vec z))
\varepsilon^I_{\mu[p]}(q(\vec z))
\widetilde\varepsilon^J_{\nu[p]}(q(\vec z))\\ &+\text{c.c.},
\end{aligned}
\end{equation*}
with $K^{\text{col}}(\Vec{z}):=\frac{\pi^{p}(1+|\vec z|^2)^{p}}{i^p}$ and where we used the Gaussian integral
\[
\int d^{2p}\vec s\,
e^{-i\omega\frac{|\vec s|^2}{1+|\vec z|^2}}
=
\left(
\frac{\pi(1+|\vec z|^2)}{i\omega}
\right)^{p}.
\]

    \item \textbf{Regular region.} the regular region is where
\begin{equation}
    \omega \sim \frac{1}{r}.
\end{equation}
We assume the small-frequency behaviour
\[
\mathfrak{dc}_{IJ}(\omega q(\vec w))
\sim
\omega^{\beta_{\mathfrak{dc}}-2p}
\mathfrak{dc}^{(0)}_{IJ}(q(\vec w)).
\]
Then from \eqref{exdcf} we have
\begin{equation*}
\begin{aligned}
\mathfrak{DC}^{\rm reg}_{\mu[p];\nu[p]}
\sim
&\int_0^\infty d\omega\,
\omega^{\beta_{\mathfrak{dc}}-1}
\int d^{2p}\vec w\,
e^{-i\omega r\frac{|\vec w-\vec z|^2}{1+|\vec z|^2}}
\mathfrak{dc}^{(0)}_{IJ}(q(\vec w))
\varepsilon^I_{\mu[p]}(q(\vec w))
\widetilde\varepsilon^J_{\nu[p]}(q(\vec w))\\
&+\text{c.c.}
\end{aligned}
\end{equation*}
and using the integral definition of the Euler $\Gamma$-function we get
\begin{equation*}
\begin{aligned}
\mathfrak{DC}^{\rm reg}_{\mu[p];\nu[p]}
\sim
&\frac{K^{\text{reg}}(\Vec{z})}{r^{\beta_{\mathfrak{dc}}}}
\int d^{2p}\vec w\,
\frac{
\mathfrak{dc}^{(0)}_{IJ}(q(\vec w))
\varepsilon^I_{\mu[p]}(q(\vec w))
\widetilde\varepsilon^J_{\nu[p]}(q(\vec w))
}{
2|\vec w-\vec z|^{2\beta_{\mathfrak{dc}}}
}\\
&+\text{c.c.}
\end{aligned}
\end{equation*}
where  $K^{\text{reg}}(\Vec{z}):=\frac{(1+|\vec z|^2)^{\beta_{\mathfrak{dc}}}
\Gamma(\beta_{\mathfrak{dc}})}{i^{\mathfrak{dc}}}$.

If the single-copy fields in \eqref{DCfield} fall-oﬀ like $\mathcal{O}(r^{-p})$ at null infinity then we have, in the above parametrisation,
\[
\beta_C=p,
\quad
\beta_{\widetilde C}=p,
\quad
\beta_\Phi=p;
\]
and using the first of \eqref{relcoef} we get
\[
\beta_{\mathfrak{dc}}
=
\beta_C+\beta_{\widetilde C}-\beta_\Phi
=
p+p-p
=
p.
\]
\end{itemize}

Combining the two regions, the leading asymptotic behaviour of the double-copy field is therefore
\begin{equation}
\mathfrak{DC}_{\mu[p];\nu[p]}(u,r,\vec z)
\sim
\frac{1}{r^p}
\mathfrak{DC}^{(p)}_{\mu[p];\nu[p]}(u,\vec z)
\end{equation}
where the coefficient receives two contributions,
\begin{equation}
\mathfrak{DC}^{(p)}_{\mu[p];\nu[p]}
:=
\mathfrak{DC}^{(p),{\rm col}}_{\mu[p];\nu[p]}(u,\Vec{z})
+
\mathfrak{DC}^{(p),{\rm reg}}_{\mu[p];\nu[p]}(\Vec{z}).
\end{equation}
The collinear contribution contains arbitrary retarded-time dependence and
captures radiation, while the regular contribution is controlled by the
soft-frequency behaviour of the Fourier coefficients. This shows that, as for the double Maxwell case \cite{Ferrero:2024lrm}, for single-copy mass-shell fields with radiation fall-oﬀs in Lorenz gauge, the double-copy
field is in the same gauge and displays the same radiation fall-oﬀs.

Let us comment on the localisation of the regular contribution in
\(D_c=2p+2\). The relevant physical value of the soft exponent is \(\beta_{\mathfrak{dc}}=p\). In fact the kernel $
2|\vec w-\vec z|^{2\beta_{\mathfrak{dc}}}$ becomes singular precisely when
\(
2\beta_{\mathfrak{dc}}=2p,
\)
namely when the power of \(|\vec w-\vec z|\) reaches the dimension of the
angular integration space. There is, however, a difference with respect to the \(D=4\) case. After adding
the complex conjugate, the phase of \((ir)^{-\beta_{\mathfrak{dc}}}\) produces the factor
\begin{equation}
(ir)^{-\beta_{\mathfrak{dc}}}+(-ir)^{-\beta_{\mathfrak{dc}}}
=
2\cos\left(\frac{\pi\beta_{\mathfrak{dc}}}{2}\right)r^{-\beta_{\mathfrak{dc}}}.
\end{equation}
In \(D=4\), one has \(p=1\), and the zero of
\(\cos(\pi\beta_{\mathfrak{dc}}/2)\) at \(\beta_{\mathfrak{dc}}=1\) cancels the simple pole of the regulated
kernel \(|\vec w-\vec z|^{-2\beta_{\mathfrak{dc}}}\). This leaves a finite contact term
proportional to \(\delta^{(2)}(\vec w-\vec z)\), which is the localisation used
in the four-dimensional analysis. In \(D_c=2p+2\), the same cancellation depends on the parity of \(p\). If \(p\) is
odd, then
\begin{equation}
\cos\left(\frac{\pi p}{2}\right)=0,
\end{equation}
and the zero of the cosine cancels the pole of the distributional kernel at
\(\beta_{\mathfrak{dc}}=p\), again leaving a finite local contribution supported at
\(\vec w=\vec z\). If \(p\) is even, instead,
\begin{equation}
\cos\left(\frac{\pi p}{2}\right)=(-1)^{p/2}\neq 0,
\end{equation}
so the cosine does not cancel the pole. In this case the limit \(\beta_{\mathfrak{dc}}\to p\)
must be understood through a regulator and a subtraction prescription. A
convenient way to proceed is to keep \(\beta_{\mathfrak{dc}}\neq p\), isolate the singular local
piece and define the finite part of the
kernel by subtracting the pole:
\begin{equation}
\left[
|\vec w-\vec z|^{-2p}
\right]_{\mathrm{ren}}
:=
\operatorname{FP}_{\beta_{\mathfrak{dc}}\to p}
\left[
|\vec w-\vec z|^{-2\beta_{\mathfrak{dc}}}
-
\frac{\pi^p}{\Gamma(p)}
\frac{\delta^{(2p)}(\vec w-\vec z)}{p-\beta_{\mathfrak{dc}}}
\right].
\label{RenKernelEvenp}
\end{equation}
With this prescription, the regular contribution splits into a local contact
term, supported at \(\vec w=\vec z\), plus a finite non-local distributional
part. The precise finite local counterterm is scheme-dependent but the
existence of the contact term is not: it reflects the fact that, at the
radiative value \(\beta_{\mathfrak{dc}}=p\), the regular-region kernel reaches the critical
homogeneity degree in \(2p\) angular dimensions.

Finally, the Lorenz conditions imply improved fall-offs for radial components.
Indeed, transversality of the polarisation tensors gives
\begin{equation}
q^{\mu_1}(\vec z)
\varepsilon^I_{\mu[p]}(\vec z)=0,
\quad
q^{\nu_1}(\vec z)
\widetilde\varepsilon^J_{\nu[}(\vec z)=0.
\end{equation}
Since
\begin{equation}
\partial_r x^\mu
=
\frac{2}{1+|\vec z|^2}q^\mu(\vec z),
\end{equation}
any component of \(\mathfrak{DC}_{\mu[p];\nu[p]}\) carrying a radial index in either family
is suppressed by one additional power of \(r\). Thus
\begin{equation}
\mathfrak{DC}_{r\mu[p-1];\nu[p]}=\mathcal{O}(r^{-p-1}),
\quad
\mathfrak{DC}_{\mu[p];r\nu[p-1]}=\mathcal{O}(r^{-p-1}),
\end{equation}
while the purely angular components scale as
\begin{equation}
\mathfrak{DC}_{i[p];j[p]}=\mathcal{O}(r^p),
\end{equation}
because each angular covariant component carries a factor of \(r\) from the
Jacobian.

\subsection{Null infinity behaviour of the double-copy gauge parameters}
Let us discuss the behaviour of the double-copy gauge parameters. Before this we briefly review the conditions on the $r \rightarrow \infty$ expansion of the single-copy parameters which allow to describe $p$-form asymptotic symmetries \cite{Romoli:2025map,manzf,Manzoni:2024tow,Esmaeili:2020eua}. 

The gauge parameter and all its gauge-for-gauge descendants must satisfy free wave
equations:
\begin{equation}
\begin{aligned}
&\square \epsilon_{\mu[p-1]}=0,
\qquad
\square \epsilon_{\mu[p-2]}=0,
\qquad
\ldots,
\qquad
\square \epsilon=0;\\
&\square \widetilde \epsilon_{\mu[p-1]}=0,
\qquad
\square \widetilde \epsilon_{\mu[p-2]}=0,
\qquad
\ldots,
\qquad
\square \widetilde \epsilon=0.
\end{aligned}
\end{equation}
This is the higher-form analogue of the residual Lorenz-gauge condition in Maxwell
theory. In particular, the asymptotic parameter is not arbitrary but is constrained
both by the wave equation and by the tower of gauge-for-gauge redundancies.\\
In Bondi coordinates, the relevant components
of the large gauge parameter are the purely angular ones,
\(
\epsilon_{i[p-1]}\) and  \(\widetilde \epsilon_{i[p-1]}.
\)
They are assumed to admit a polyhomogeneous expansion in the radial coordinate,
that is, an expansion involving both powers of \(r\) and logarithmic terms:
\begin{equation}
\epsilon_{i{[p-1]}}
=
\sum_n
\frac{
\epsilon^{(n)}_{i[p-1]}(u,\Vec{z})
+
\bar\epsilon^{(n)}_{i[p-1]}(u,\Vec{z})\log r
}{r^n} .
\end{equation}
and similar for $\widetilde \epsilon_{i[p-1]}$. In the following we refer only to $\epsilon_{\mu[p-1]}$ but the very same considerations hold also for $ \widetilde \epsilon_{\mu[p-1]}$. The presence of logarithmic terms is important because, in Lorenz gauge, purely
power-law expansions can be too restrictive and may remove the non-trivial leading
large gauge data. In the critical dimension the leading angular component of the residual gauge
parameter is of order \(\mathcal{O}(1)\), so
\begin{equation}
\epsilon_{i[p-1]}
=
\epsilon^{(0)}_{i[p-1]}(\Vec{z})
+
\sum_{n\geq 1}
\frac{
\epsilon^{(n)}_{i[p-1]}(u,\Vec{z})
+
\bar\epsilon^{(n)}_{i[p-1]}(u,\Vec{z})\log r
}{r^n} .
\end{equation}
The leading coefficient
\(
\epsilon^{(0)}_{i[p-1]}(\Vec{z})
\)
is a \((p-1)\)-form on the celestial sphere \(S^{2p}\). It is the higher-form analogue
of the leading large gauge parameter in four-dimensional electromagnetism.

The main conclusion is that the asymptotic symmetries of a \(p\)-form gauge theory
are generated by residual \((p-1)\)-form parameters whose leading angular component
survives at null infinity. In Lorenz gauge, these parameters must satisfy wave
equations and are naturally described by polyhomogeneous radial expansions. In the
critical dimension \(D_c=2p+2\), the leading large-gauge parameter is finite at null
infinity and takes the form
\begin{equation}
\epsilon_{i[p-1]}
=
\epsilon^{(0)}_{i[p-1]}(\Vec{z})
+
\cdots \, .
\end{equation}
This \(\mathcal{O}(1)\) celestial \((p-1)\)-form is the parameter entering the finite, non-vanishing
asymptotic charges of the $p$-form gauge theory. Similar considerations holds for $\widetilde \epsilon_{i[p-1]}$.

We expand the parameter in modes as
\begin{equation}
\epsilon_{\mu[p-1]}(x)
=
\int_k
e^{ik\cdot x}
c^{(\epsilon)}_I(k)\,
\varepsilon^I_{\mu[p-1]}(k),
\end{equation}
where \(\varepsilon^I_{\mu[p-1]}\) are transverse \((p-1)\)-form polarisations. We use
Bondi-like coordinates in momentum space, i.e. the second of \eqref{bondiebondilike}; defining
\begin{equation}
\rho_z(\Vec{w}):=
\frac{|\Vec{w}-\Vec{z}|^2}{1+|\Vec{z}|^2},
\end{equation}
to write
\begin{equation}
\begin{aligned}
\epsilon_{\mu[p-1]}(x)
=&
\int_0^\infty d\omega\,\frac{\omega^{2p-1}}{2}
\int d^{2p}\Vec{w}\,
e^{-i\omega q^0(\Vec{w})u-i\omega r\rho_z(\Vec{w})}
c^{(\epsilon)}_I(\omega q(\Vec{w}))
\varepsilon^I_{\mu[p-1]}(q(\Vec{w}))\\
&+\mathrm{c.c.}
\end{aligned}
\end{equation}
The purely angular Bondi component is obtained from the Minkowskian component by multiplying by \(p-1\) angular Jacobians, so in order to have
\(
\epsilon_{i[p-1]}=\mathcal{O}(1),
\) as wanted,
the corresponding Minkowskian component must scale as \(\mathcal{O}(r^{-(p-1)})\).
It is therefore natural to introduce a regulator \(\beta\) and to take the leading
soft homogeneity to be
\begin{equation}
\beta \to p-1 .
\end{equation}

Let us first discuss what would happen if we include a logarithmic soft branch
already at leading order. Namely, suppose that
\begin{equation}
c^{(\epsilon)}_I(\omega q(\Vec{w}))
\sim
\omega^{\beta-2p}
\left[
b^{(\epsilon)}_{0,I}(\Vec{w})
-
\log\omega\,a^{(\epsilon)}_{0,I}(\Vec{w})
\right].
\end{equation}
The $\omega$ integration produces a $\mathcal{O}(r^{-\beta})$ behaviour and after passing to the angular Bondi component, we get
a factor \(\mathcal{O}(r^{p-1-\beta})\). At \(\beta \to p-1\), the first branch
produces a finite leading contribution, while the logarithmic branch will produce an
overleading \(\log r\) term:
\begin{equation}
\epsilon_{i[p-1]}
\sim
\log r\,
\left(
\mathcal K_{p-1}a^{(\epsilon)}_0
\right)_{i[p-1]}(\Vec{z})
+
\mathcal{O}(r^0).
\end{equation}
Here the integral operator \(\mathcal K_\ell\) is defined by
\begin{equation}
\left(
\mathcal K_\ell f
\right)_{i[p-1]}(\Vec{z})
:=
\int d^{2p}\Vec{w}\,
\rho_z(\Vec{w})^{-\ell}
\,
\mathbb J^I_{i[p-1]}(\Vec{z},\Vec{w})\,
f_I(\Vec{w}),
\end{equation}
where
\begin{equation}
\mathbb J^I_{i[p-1]}(\Vec{z},\Vec{w})
:=
r^{-(p-1)}
\frac{\partial x^{\mu_1}}{\partial z^{i_1}}
\cdots
\frac{\partial x^{\mu_{p-1}}}{\partial z^{i_{p-1}}}
e^I_{\mu[p-1]}(q(\Vec{w})).
\end{equation}
Therefore the overleading term generated by a leading
\(\omega^{\beta-2p}\log\omega\) branch is absent only if
\begin{equation}
a^{(\epsilon)}_0\in \ker (\mathcal K_{p-1}),
\end{equation}
namely
\begin{equation}
\int d^{2p}\Vec{w}\,
\rho_z(\Vec{w})^{-(p-1)}
\,
\mathbb J^I_{i[p-1]}(\Vec{z},\Vec{w})\,
a^{(\epsilon)}_{0,I}(\Vec{w})
=
0
\qquad
\forall \Vec{z}\in S^{2p}.
\end{equation}
This condition is much stronger than the total-derivative condition appearing in the
four-dimensional Maxwell case \cite{Ferrero:2024lrm}. Indeed, for \(p=1\) we have
\(\beta \to 0\) and the kernel degenerates to a constant kernel; the condition reduces
to the vanishing of the integral of \(a^{(\epsilon)}_0\), which can be achieved by
choosing it to be a total derivative. For \(p>1\), instead, the kernel is non-trivial and the condition \(a^{(\epsilon)}_0\in\ker(\mathcal K_{p-1})\) is a
non-local constraint on the leading soft data. For this reason, we do not include a
leading logarithmic soft branch since the condition \(a^{(\epsilon)}_0\in\ker(\mathcal K_{p-1})\) could be too strong. 

We therefore take the expansion to be
\begin{equation}\label{expcepsi}
c^{(\epsilon)}_I(\omega q(\Vec{w}))
\sim
i\omega^{\beta-2p}(\Re(b^{(\epsilon)}_{0,I}(\Vec{w}))+i\Im(b^{(\epsilon)}_{0,I}(\Vec{w})))
+
\omega^{
\beta+1-2p}
\left[
b^{(\epsilon)}_{1,I}(\Vec{w})
-
\log\omega\,a^{(\epsilon)}_{1,I}(\Vec{w})
\right]+ ...
\end{equation}
where the first term gives the finite leading large-gauge datum. Performing the $\omega$-integral we get
\begin{equation}
    \epsilon^{(0)}_{i[p-1]}(\Vec{z}) \propto \frac{\Gamma(\beta)}{r^{\beta-p+1}}\left(2\sin\left(\frac{\pi \beta}{2}\right)I^{(\beta,p)}_{\Re}-2\cos\left(\frac{\pi \beta}{2}\right)I^{(\beta,p)}_{\Im}\right)
\end{equation}
where
\begin{equation}
    I^{(\beta,p)}_{\Re}:=(\mathcal{K}_{\beta}\Re(b^{(\epsilon)}_{0,I}(\Vec{w})))_{i[p-1]}(\Vec{z}), \quad I^{(\beta,p)}_{\Im}:=(\mathcal{K}_{\beta}\Im(b^{(\epsilon)}_{0,I}(\Vec{w})))_{i[p-1]}(\Vec{z}).
\end{equation}
Taking the limit $\beta \to p-1$ we get
\begin{equation}
     \epsilon^{(0)}_{i[p-1]}(\Vec{z}) \propto {\Gamma(p-1)}\left(2\sin\left(\frac{\pi (p-1)}{2}\right)I^{(p-1,p)}_{\Re}-2\cos\left(\frac{\pi (p-1)}{2}\right)I^{(p-1,p)}_{\Im}\right).
\end{equation}
We note that if $p>1$ is even then $p-1$ is odd and so only the real part $I^{(p-1,p)}_{\Re}$ survives while if $p>1$ is odd then $p-1$ is even and so only the imaginary part $I^{(p-1,p)}_{\Im}$ survives. The case $p=1$ deserves more attentions since in this case $\Gamma(\beta)$ develops a pole. For $p=1$ we have
\begin{equation}
\epsilon^{(0)}(\Vec{z}) \propto 
\Gamma(\beta)r^{-\beta}
\left[
2\sin\left(\frac{\pi\beta}{2}\right) I^{(\beta,1)}_{\Re}
-
2\cos\left(\frac{\pi\beta}{2}\right) I^{(\beta,1)}_{\Im}
\right];
\end{equation}
using the expansions
\begin{equation}
\begin{aligned}
&\rho_z(w)^{-\beta}
\sim
1-\beta\log\rho_z(w)+\mathcal{O}(\beta^2),\\
&I_{\Re}^{(\beta,1)}
\sim
B_{\Re}-\beta L_{\Re}(z)+\mathcal{O}(\beta^2), \quad I_{\Im}^{(\beta,1)}
\sim
B_{\Im}-\beta L_{\Im}(z)+\mathcal{O}(\beta^2),\\
&\Gamma(\beta)
\sim
\frac{1}{\beta}-\gamma_E+\mathcal{O}(\beta),\\
&r^{-\beta}
\sim
1-\beta\log r+\mathcal{O}(\beta^2),\\
&\sin\left(\frac{\pi\beta}{2}\right)
\sim
\frac{\pi\beta}{2}+\mathcal{O}(\beta^3), \quad \cos\left(\frac{\pi\beta}{2}\right)
\sim
1+O(\beta^2).
\end{aligned}
\end{equation}

where
\begin{equation}
\begin{aligned}
&B_{\Re}:=\int d^2w\,b_{\Re}(w),
\qquad
B_{\Im}=\int d^2w\,b_{\Im}(w),\\
&L_{\Re}(z)=\int d^2w\,b_{\Re}(w)\log\rho_z(w),
\qquad
L_{\Im}(z)=\int d^2w\,b_{\Im}(w)\log\rho_z(w),
\end{aligned}
\end{equation}
we get
\begin{equation}
\begin{aligned}
\epsilon^{(0)}(\Vec{z})
&\propto 
\pi B_R-\frac{2B_I}{\beta}
+
2L_I(z)
+
2B_I\log r
+
2\gamma_E B_I
+
O(\beta).
\end{aligned}
\end{equation}
Hence, in the limit \(\beta\to0\) we have a pole and a $\log r$ term; in order to avoid both we impose
\begin{equation}
\int d^2w\,b_I(w)=0,
\end{equation}
which means that $\Im(b^{(\epsilon)}_{0,I})$ has no monopol term in its spherical harmonics expansions (eventually we could choose $\Im(b^{(\epsilon)}_{0,I})=\Delta^2f(\Vec{w})$). Under this condition the finite leading contribution becomes
\begin{equation}
\epsilon^{(0)}(\Vec{z})
\propto \int d^2w\,b_R(w)
+
2\int d^2w\,b_I(w)\log\rho_z(w).
\end{equation}
Therefore the real part gives only the global mode (as expected form the analysis in \cite{Ferrero:2024lrm}), whereas the imaginary part, provided it has vanishing zero mode, gives a non-trivial angular contribution.

The first subleading terms are obtained from the first subleading term of expansion \eqref{expcepsi} and produces
the expected polyhomogeneous term
\begin{equation}
\bar{\epsilon}^{(1)}_{i[p-1]}(u,\Vec{z}) \propto \frac{\log r}{r}
\left(
\mathcal K_p a^{(\epsilon)}_1
\right)_{i[p-1]} .
\end{equation}

We now pass to the double-copy parameter $\alpha_{\mu[p-1];\nu[p]}$, in momentum space we have
\begin{equation}
c^{(\alpha)}_{IJ}(k)
=
c^{(\epsilon)}_I(k)\,
\frac{\widetilde c_J(k)}{\phi(k)}
\end{equation}
and the single-copy \(p\)-form and the spectator scalar both have radiative fall-off
\(\mathcal{{O}}(r^{-p})\) in Minkowskian components; therefore their leading soft behaviour is
\begin{equation}
\widetilde c_J(\omega q(w))
\sim
\omega^{-p}\widetilde c^{(0)}_J(q(w)),
\qquad
\phi(\omega q(w))
\sim
\omega^{-p}\phi^{(0)}(q(w)),
\end{equation}
therefore, it follows that the $\omega$-scaling of the Fourier coeffcient of the double-copy parameter $\alpha_{\mu[p-1];\nu[p]}$ is the same scaling as that of the coefficient of $\epsilon_{\mu[p-1]}$
\begin{align}
c^{(\alpha)}_{IJ}(\omega q(w))
&\sim
i\omega^{\beta-2p}(\Re(
b^{(\alpha)}_{0,IJ}(w))+i\Im(
b^{(\alpha)}_{0,IJ}(w)))
\end{align}
with
\begin{equation}
\Re(b^{(\alpha)}_{0,IJ})
=
\Re(b^{(\epsilon)}_{0,I})\frac{\widetilde c_{0,J}(k)}{\phi_0(k)}, \quad \Im(b^{(\alpha)}_{0,IJ})
=
\Im(b^{(\epsilon)}_{0,I})\frac{\widetilde c_{0,J}(k)}{\phi_0(k)},
\end{equation}
Thus the double-copy parameter inherits the same soft homogeneity as the single-copy residual parameter; therefore its $r  \to \infty$ expansion contains, in Minkowskian component, a leading term $\mathcal{O}(r^{-(p-1)})$ and a first subleading term $\mathcal{O}({\frac{\log r}{r^{p}}})$ inheriting the polyhomogeneous expansion. The component \(\alpha_{i[p-1];j[p]}\) carries \(2p-1\) angular indices; since the
Minkowskian component scales as \(r^{-(p-1)}\), the all-angular Bondi component scales
as
\begin{equation}
\alpha_{i[p-1];j[p]}\sim \mathcal O(r^p).
\end{equation}
For $p=1$ there is a caveat to be addressed. The overleading and pole terms are in this case proportional to the 2-sphere integral of $\Im(b^{(\alpha)}_{0,IJ})$. The condition according to which $\Im(b^{(\epsilon)}_{0,I})$ has no monopole term in its expansion in spherical harmonics does not guarantee a priori that $\Im(b^{(\alpha)}_{0,IJ})$ does not have one due to the possible monopole couplings with the factor $\frac{\widetilde c_{0,J}(k)}{\phi_0(k)}$. Therefore the natural request would be that that the leading soft ratio $\frac{\widetilde c_{0,J}(k)}{\phi_0(k)}$ does not generate a zero-mode in $\Im(b^{(\alpha)}_{0,IJ})$. Another possible way is to follow the choice $\Im(b^{(\epsilon)}_{0,I})=\Delta^2f(\Vec{w})$; so that, following the very same reasoning of \cite{Ferrero:2024lrm} but in the imaginary sector, we cancel out the overlieading and pole terms.

Let us note that the integral writing of the double-copy parameter contains a term of the form $e^{-i\omega q^0(\Vec{w})u}$ that is expanded as $e^{-i\omega q^0(w)u}
=
1
-
i\omega q^0(w)u
+
\mathcal O(\omega^2u^2).$ Therefore the leading order in $\omega$ is $u$-independent but retains an arbitrary dependence form the angular variables. This translates into a leading order in the power expansion of $r$ independent of $u$. The analysis of the second double-copy parameter is identical.

\section{double-copy asymptotic symmetries}\label{sec:4}

Since the two single-copy fields are taken in Lorenz gauge and the residual gauge parameters satisfy the corresponding free wave equations, the double-copy parameters \eqref{eq:pargauge} obey
\begin{equation}
\square \alpha_{\mu[p-1];\nu[p]}=0,
\qquad
\square \widetilde\alpha_{\mu[p];\nu[p-1]}=0 ,
\end{equation}
together with the double Lorenz-like gauge conditions
\begin{equation}
\begin{aligned}
&\partial^\rho \alpha_{\rho\mu[p-2];\nu[p]}=0,
\quad
\partial^\rho \alpha_{\mu[p-1];\rho\nu[p-1]}=0, \\
&\partial^\rho \widetilde\alpha_{\rho\mu[p-1];\nu[p-1]}=0,
\quad
\partial^\rho \widetilde\alpha_{\mu[p];\rho\nu[p-2]}=0.
\end{aligned}
\end{equation}
Therefore the residual double-copy gauge parameters are not arbitrary tensor-valued forms on \(\mathscr I^+\) but are constrained by the same asymptotic equations that follow from the Lorenz-like gauge in the single-copy $p$-form theory. Due to the above conditions also the gauge parameters $\Lambda_{\rho[2p-s-1],\sigma[s]}$ and 
$\Xi_{\rho[2p-s],\sigma[s-1]}$ both satisfy the free wave equation and the Lorentz-like gauge conditions.

\subsection{Asymptotic charges}
The asymptotic charges of the fields contained in the double-copy multiplet is given by
\begin{equation}
\begin{aligned}
     Q_{\Phi_{\rho[2p-s],\sigma[s]}}[S_u^{2p}]:&=\lim_{r \to \infty}\oint_{S^{2p}_u} \mathfrak{PH}_{ruk_1...k_{2p-1}}\big[\Xi^{k_1...k_{2p-1}}+\lambda\Lambda^{k_1...k_{2p-1}}\big]r^{2p}d\Omega=\\
    &=\lim_{r \to \infty}\oint_{S^{2p}_u} \mathfrak{PH}_{ru\tilde{k}_1...\tilde{k}_{2p-1}}\big[\Xi_{k_1...k_{2p-1}}+\lambda\Lambda_{k_1...k_{2p-1}}\big]r^{2p-4p+2}d\Omega_{2p-1}.
\end{aligned}
\end{equation}
where $d\Omega_{2p-1}:=\gamma^{k_1\tilde{k}_1}...\gamma^{k_{2p-2}\tilde{k}_{2p-1}}d\Omega$. This is taken in analogy with $p$-form asymptotic charges and Curtright hook field charge in arbitrary dimension \cite{Manzoni:2024tow,Manzoni:2026skv,manzf}.

For the gauge parameter components relevant to the asymptotic charges we have
\begin{equation}\label{orderdc}
\alpha_{i[p-1];j[p]} \sim \mathcal{O}(r^p), \quad \widetilde\alpha_{i[p];j[p-1]} \sim \mathcal{O}(r^p)
\end{equation}
therefore also the gauge parameters $\Xi_{k_1...k_{2p-1}}$ and $\Lambda_{k_1...k_{2p-1}}$ are order $\mathcal{O}(r^p)$ since they are linear combinations of \eqref{orderdc}. At this point we need to compute the leading order of the projected partial field strength $\mathfrak{PH}_{ruk_1...k_{2p-1}}$; this can be computed using its definition through the convolutional double-copy.
By similar considerations of those applied to derive the double-copy gauge parameters leading order we find that
\begin{equation}
    \mathfrak{PH}_{ruk_1...k_{2p-1}} \sim \mathcal{O}(r^{p-2}).
\end{equation}
Indeed, the Fourier coeffcients $\widetilde c_J(k)$ and $\phi(k)$ have the same $\omega$-scaling and so the Fourier coeffcient of $\mathfrak{PH}_{\mu[2p+1-s]\nu[s]}$ has the same expansion of the Fourier coeffcient of the field strength $H_{\mu[p+1]}$ of the $p$-form $C_p$. Therefore, its Minkowskian components scale as $\mathfrak{PH}_{\mu[p+1]\nu[p]}\sim H_{\mu[p+1]} \sim \mathcal{O}(r^{-p-1})$; since we are interested in the components $\mathfrak{PH}_{ruk_1...k_{2p-1}}$ we multiply by the factor $r^{2p-1}$ coming from the Jacobian to get the final scaling. Here a remarkable fact occurs: the convolutional double-copy transfers information from the field strength of the $p$-form $C_p$. The cancellation of the leading term in the field strength components $H_{rik_1...k_{2p-1}}$ of the $p$-form $C_p$, which allows for the finiteness of the $p$-form charges, is inherited from $\mathfrak{PH}_{ruk_1...k_{2p-1}}$. 

The charge turn out to be $\mathcal{O}(1)$ and non-vanishing
\begin{equation}
\begin{aligned}
     Q_{\Phi_{\rho[2p-s],\sigma[s]}}[S_u^{2p}]&=\oint_{S^{2p}_u} \mathfrak{PH}^{(-p+2)}_{ru\tilde{k}_1...\tilde{k}_{2p-1}}\big[\Xi^{(-p)}_{k_1...k_{2p-1}}+\lambda\Lambda^{(-p)}_{k_1...k_{2p-1}}\big]d\Omega_{2p-1}
\end{aligned}
\end{equation}
since $p-2+p+2p-4p+2=0.$ This provide an explicit construction of asymptotic charges for mixed symmetry tensors of hook and window type, showing the existence of finite and non-vanishing asymptotic charges.

To be consistent with the previous $p=1$ analysis \cite{Ferrero:2024lrm} we look to $Q_{\Phi_{[\mu \nu]}}$ and $Q_{\Phi_{(\mu \nu)}}$; these are given by
\begin{equation}
\begin{aligned}
     &Q_{\Phi_{[\mu \nu]}}[S_u^{2}]=\lambda\oint_{S^{2}_u} \mathfrak{P}_{(0)}\mathfrak{H}^{(1)}_{ru\tilde{k}_1}\Lambda^{(-1)}_{k_1}\gamma^{\tilde{k}_1k_1}d\Omega,\\
     &Q_{\Phi_{(\mu \nu)}}[S_u^{2}]=\oint_{S^{2}_u} \mathfrak{P}_{(1)}\mathfrak{H}^{(1)}_{ru\tilde{k}_1}\Xi^{(-1)}_{k_1}\gamma^{\tilde{k}_1k_1}d\Omega.
\end{aligned}
\end{equation}
Now 
\begin{equation}
\mathfrak{P}_{(0)}\mathfrak{H}^{(1)}_{ru\tilde{k}_1}\equiv\mathcal{H}^{(1)}_{ru\tilde{k}_1},
\end{equation}
where $\mathcal{H}$ is the field strength of the 2-form who lives in the double-copy multiplet, while 
\begin{equation}
    \mathfrak{P}_{(1)}\mathfrak{H}^{(1)}_{ru\tilde{k}_1}=\frac{1}{2}D^j\Phi_{(\tilde{k}_1j)}^{(-1)}+\frac{1}{4}D_{\tilde{k}_1}(\Tr(\Phi_{(\mu \nu)}))^{(-1)}
\end{equation}
due to the fact that, because of \eqref{peppe}, the field $\Phi_{(ij)}$ is in de Donder gauge. Therefore for the 2-form field $\Phi_{[\mu \nu]}$
\begin{equation}
\begin{aligned}
     Q_{\Phi_{[\mu \nu]}}[S_u^{2}]=\lambda\oint_{S^{2}_u} \mathcal{H}^{(1)}_{ru\tilde{k}_1}\Lambda^{(-1)}_{k_1}\gamma^{\tilde{k}_1k_1}d\Omega,
\end{aligned}
\end{equation}
which is exactly, up to numerical factors, the expected 2-form charge both from the asymptotic analysis \cite{manzf,Manzoni:2024tow} and double-copy analysis in $D=4$ \cite{Ferrero:2024lrm}. For the graviton field $\Phi_{(\mu \nu)}$, using that $\Xi^{\mu}$ is a supertranslation vector (which follows by a very similar analysis to that performed in \cite{Ferrero:2024lrm}), we have 
\begin{equation}
    Q_{\Phi_{(\mu \nu)}}[S_u^{2}]=-\frac{1}{2}\oint_{S^{2}_u} \big[D^j\Phi_{(\tilde{k}_1j)}^{(-1)}+\frac{1}{2}D_{\tilde{k}_1}(\Tr(\Phi_{(\mu \nu)}))^{(-1)}\big]D_{k_1}T(\Vec{z})\gamma^{\tilde{k}_1k_1}d\Omega;
\end{equation}
integrating by parts we recover the BMS$_4$-supertranslations and the scalar charge.

\section{Conclusion and Outlook}\label{sec:5}

In this work we extended the convolutional double-copy construction of asymptotic symmetries from four-dimensional Maxwell theory to massless \(p\)-form gauge theories in the critical dimension \( D_c = 2p+2 . \) A main result is that the infrared structure of the double-copy field is inherited, in a precise sense, from the asymptotic behaviour of its single-copy constituents. Starting from two \(p\)-form gauge fields in Lorenz gauge and a biadjoint spectator scalar, the convolutional product defines a bi-form $\mathfrak{DC}_{p;p}$ whose asymptotic radial expansion is controlled by the same collinear and regular regions that determine the behaviour of the single-copy fields. The double-copy therefore organises not only the leading radiative fall-offs but also the residual gauge parameters, their logarithmic polyhomogeneous terms and the associated asymptotic charges. A distinctive feature of the construction is that the double copy bi-form is not a single irreducible field. Its irreducible content is obtained by decomposing the tensor product \(\Lambda^p(T^\ast M)\otimes \Lambda^p(T^\ast M) \) so that the double-copy multiplet contains a \(2p\)-form, a tower of two-column mixed-symmetry fields and trace descendants. The critical dimension makes this multiplet particularly natural. Indeed, the component of Young type \( (2p-1,1) \) is a Curtright-like field, and hence carries the degrees of freedom of a dual graviton. In this sense, gravitational data are present for every value of \(p\), with the ordinary four-dimensional graviton arising as the first member of this family. We have shown that the asymptotic charges associated with the Young-projected double-copy fields are controlled by the leading celestial data of the residual \(p\)-form gauge transformations and, as in the spin-one case, purely power-law expansions in Lorenz gauge are too restrictive. The final charge is non-vanishing of $\mathcal{O}(1)$ and provides a systematic construction of asymptotic charges for hook-like and window fields coherent with $p$-forms and (2,1) Curtrigth field asymptotic charge.

The present analysis opens several natural directions. The first is to relax the assumption that the two single-copy fields have the same degree. One may instead consider the convolutional product of a \(p\)-form and a \(q\)-form. After Young projection, this object generates mixed-symmetry fields with two columns of unequal length. This setting is particularly interesting when the two single-copy fields are related by Hodge or Young duality, for instance when \( q = D-p-2 . \) In such cases, one expects the double-copy to intertwine electric and magnetic large gauge data, generalising the familiar relation between scalar charges and two-form large gauge transformations in four dimensions. A systematic treatment of the \((p,q)\)-form double-copy should therefore clarify how dual formulations of the single-copy theories are encoded in the asymptotic symmetries of the double-copy multiplet. \\ A second direction concerns the relation with twistor methods and the Penrose transform. Since the Penrose transform maps twistor cohomology classes to spacetime massless fields, it is natural to ask whether the convolutional double-copy admits an equivalent formulation directly at the level of twistor data. In such a picture, the double-copy would be realised before passing to spacetime, as a product structure between cohomological representatives whose Penrose transforms give the spacetime fields. This perspective could provide a natural language for understanding how celestial data, soft modes and asymptotic charges are encoded in the double-copy construction. \\
Finally, the structure uncovered here suggests a broader \(N\)-fold generalisation Instead of a bilinear double-copy, we may consider a $N$-multiple copy object that naturally carries \(N\) independent antisymmetric families of indices. After projection onto irreducible representations, it generates mixed-symmetry gauge fields associated with Young diagrams with up to \(N\) columns. Moreoveer we note that the \(N\)-multiple copy of \(N\) one-forms contains a spin-\(N\) sector,
selected by projecting onto the totally symmetric component. The same
sector can be obtained also from the double copy of a symmetric spin-\((N-1)\)
field and a 1-form. If the spin-\((N-1)\) input is itself obtained by
symmetrizing the multiple copy of the first \(N-1\) one-forms, and the two
constructions use the same effective spectator kernel, then associativity
of the convolution allows the factors to be regrouped. The final
symmetrization absorbs the intermediate one and
the two constructions agree in the totally symmetric sector,
while the full \(N\)-multiple copy can retain additional Young-symmetry sectors. If traces are also removed at the intermediate stage, the equality holds
after the final projection onto the symmetric traceless polarizations. From this point of view, the \(p\)-form double-copy studied in this paper is the two-column sector of a more general $N$-multiple copy framework. Such an \(N\)-fold construction could provide a systematic route from elementary form gauge theories to general mixed-symmetry gauge fields passing through higher spin fields, together with their asymptotic symmetries, charges and possible duality relations. 

These directions are next points in the agenda to better unveil gauge theories, their observable and duality and their relation by means of a double/multiple copy.

\appendix

\section{Wave equation and double Lorenz gauge condition}\label{App:eqlg}
Let us show explicitly that the double-copy field inherits both the wave
equation and the Lorenz conditions. The double-copy field is defined as
\begin{equation}
    \mathfrak{DC}_{\mu[p];\nu[p]}(x)
    =
    C_{\mu[p]}\circ\Phi^{-1}\circ\widetilde C_{\nu[p]}(x),
\end{equation}
with
\begin{equation}
    (f\circ g)(x)
    :=
    \int d^{D_c} y\, f(y)g(x-y).
\end{equation}
Using associativity of the convolution, we write
\begin{equation}
    \mathfrak{DC}_{\mu[p];\nu[p]}(x)
    =
    \int d^{D_c} y\,d^{D_c} z\,
    C_{\mu[p]}(y)\,
    \Phi^{-1}(z)\,
    \widetilde C_{\nu[p]}(x-y-z).
\end{equation}
Now, derivatives commute with convolution; indeed
\begin{align}
    \partial_\rho(f\circ g)(x)
    &=
    \partial_\rho
    \int d^{D_c} y\, f(y)g(x-y)
    \nonumber\\
    &=
    \int d^{D_c} y\, f(y)\partial_\rho g(x-y)
    \nonumber\\
    &=
    f\circ\partial_\rho g ;
\end{align}
and by commutativity of the convolution
\begin{equation}
     f\circ\partial_\rho g =\partial_\rho(f\circ g)
    = \partial_\rho(g\circ f)=
    g \circ \partial_\rho f= \partial_\rho f \circ g.
\end{equation}

Using this identity twice, we get
\begin{align}
    \Box \mathfrak{DC}_{\mu[p];\nu[p]}
    &=
    \Box
    \left(
    C_{\mu[p]}\circ\Phi^{-1}\circ\widetilde C_{\nu[p]}
    \right)=
    \left(\Box C_{\mu[p]}\right)
    \circ\Phi^{-1}\circ\widetilde C_{\nu[p]}=0.
\end{align}
since
\begin{equation}
    \Box C_{\mu[p]}=0 .
\end{equation}
For the Lorenz condition we have
\begin{align}
    \partial^{\mu_1}\mathfrak{DC}_{\mu_1\mu_2\cdots\mu_p;\nu[p]}
    &=
    \partial^{\mu_1}
    \left(
    C_{\mu_1\mu_2\cdots\mu_p}
    \circ\Phi^{-1}\circ\widetilde C_{\nu[p]}
    \right)=
    \left(
    \partial^{\mu_1}C_{\mu_1\mu_2\cdots\mu_p}
    \right)
    \circ\Phi^{-1}\circ\widetilde C_{\nu[p]}=0.
\end{align}
by the Lorenz gauge condition on \(C_p\). Similarly,
\begin{align}
    \partial^{\nu_1}H_{\mu[p];\nu_1\nu_2\cdots\nu_p}=
    0 .
\end{align}
Thus the double-copy field satisfies the double Lorenz gauge conditions
\begin{equation}
    \partial^{\mu_1}\mathfrak{DC}_{\mu_1\cdots\mu_p;\nu[p]}=0,
    \qquad
    \partial^{\nu_1}\mathfrak{DC}_{\mu[p];\nu_1\cdots\nu_p}=0 .
\end{equation}

\section{Young projectors and the double-copy kinetic operator}\label{App:comm}

Let us discuss the compatibility between the decomposition of the double-copy field
into irreducible components and the quadratic kinetic operator. The double-copy
field is a bi-form,
\begin{equation}
  \mathfrak{DC}_{\mu[p];\nu[p]}
  \in
  \Lambda^p(T^*M)\otimes\Lambda^p(T^*M),
\end{equation}
with two independent antisymmetric families of indices. In order to analyss the action of the kinetic operator on the irreducible components of the double-copy multiplet, it is
convenient to use an auxiliary-variable notation. We introduce two independent
Grassmann families
\begin{equation}
  \theta_1^\mu,
  \qquad
  \theta_2^\mu,
\end{equation}
one for each antisymmetric block. The bi-form is encoded as
\begin{equation}
  \mathfrak{DC}_{p;p}(x,\theta_1,\theta_2)
  =
  \frac{1}{p!p!}
  \mathfrak{DC}_{\mu[p];\nu[p]}(x)
  \theta_1^{\mu_1}\cdots\theta_1^{\mu_p}
  \theta_2^{\nu_1}\cdots\theta_2^{\nu_p}.
\end{equation}
We define the exterior derivatives and divergences acting on the two families by
\begin{equation}
  d_a := \theta_a^\mu\partial_\mu,
  \qquad
  \delta_a :=
  \partial^\mu
  \frac{\partial}{\partial\theta_a^\mu},
  \qquad
  a=1,2.
  \label{eq:dadeltaaDefinitions}
\end{equation}
Thus \(d_1\) antisymmetrises a derivative with the first block of indices, while
\(d_2\) does the same with the second block. Similarly, \(\delta_1\) and
\(\delta_2\) are the corresponding divergences.

With these conventions, the kinetic operator appearing in the quadratic Lagrangian
can be written as
\begin{equation}
  \mathcal O
  =
  \Box
  -
  d_1\delta_1
  -
  d_2\delta_2 ;
  \label{eq:OAuxiliary}
\end{equation}
Indeed, \(d_1\delta_1 \mathfrak{DC}_{p;p}\) reproduces
\begin{equation}
  p\,\partial^{(1)}_{[\mu_1}\partial^\rho
  DC_{\rho\mu_2\cdots\mu_p];\nu[p]},
\end{equation}
while \(d_2\delta_2 \mathfrak{DC}_{p;p}\) reproduces
\begin{equation}
  p\,\partial^{(2)}_{[\nu_1}\partial^\rho
  DC_{\mu[p];\rho\nu_2\cdots\nu_p]}.
\end{equation}
We first prove that \(\mathcal O\) preserves the \(\mathrm{GL}(D)\) Young decomposition \eqref{decy}. Let
\begin{equation}
  N_a{}^b
  :=
  \theta_a^\mu
  \frac{\partial}{\partial\theta_b^\mu},
  \qquad
  a,b=1,2,
  \label{eq:FamilyGenerators}
\end{equation}
be the generators acting on the two antisymmetric families. These operators generate
the algebra of family transformations. The \(\mathrm{GL}(D)\) Young projectors associated
with the decomposition of
\(\Lambda^p\otimes\Lambda^p\) are constructed from these family generators. Thus it
is enough to show that \(\mathcal O\) commutes with \(N_a{}^b\).

The elementary commutators are
\begin{equation}
  [N_a{}^b,d_c]
  =
  \delta_c^b d_a ,
  \label{eq:Ncommd}
\end{equation}
and
\begin{equation}
  [N_a{}^b,\delta_c]
  =
  -\delta_a^c\delta_b .
  \label{eq:Ncommdelta}
\end{equation}
Using these identities, we compute
\begin{align}
  [N_a{}^b,d_c\delta_c]
  &=
  [N_a{}^b,d_c]\delta_c
  +
  d_c[N_a{}^b,\delta_c]=
  \delta_c^b d_a\delta_c
  -
  d_c\delta_a^c\delta_b .
\end{align}
Summing over \(c=1,2\), the first term gives
\begin{equation}
  \sum_{c=1}^{2}\delta_c^b d_a\delta_c
  =
  d_a\delta_b ,
\end{equation}
while the second term gives
\begin{equation}
  \sum_{c=1}^{2}d_c\delta_a^c\delta_b
  =
  d_a\delta_b .
\end{equation}
Therefore
\begin{equation}
  [N_a{}^b,d_1\delta_1+d_2\delta_2]
  =
  d_a\delta_b-d_a\delta_b
  =
  0 .
\end{equation}
Moreover,
\begin{equation}
  [N_a{}^b,\Box]=0 ,
\end{equation}
because \(N_a{}^b\) acts only on the auxiliary variables, while \(\Box\) acts only on
spacetime coordinates. Hence
\begin{equation}
  [N_a{}^b,\mathcal O]=0 .
  \label{eq:OcommutesWithFamily}
\end{equation}
Since the \(\mathrm{GL}(D)\) Young projectors are functions of the family
generators we conclude that the kinetic operator preserves each \(\mathrm{GL}(D)\) Young component of the double-copy multiplet. Equivalently, the kinetic operator $\mathcal{O}$ commute with Young projectors. Moreover, the projectors may be chosen orthogonal with respect to the natural inner product on
\(\Lambda^p\otimes\Lambda^p\). Consequently, the quadratic action splits into a sum over \(\mathrm{GL}(D)\) Young sectors showing that the fields
\begin{equation}
  (2p),\quad (2p-1,1),\quad (2p-2,2),\quad\ldots,\quad (p,p)
\end{equation}
do not mix at the quadratic level.

We now discuss traces. We introduce the trace operator
\begin{equation}
  T_{12}
  :=
  \frac{\partial}{\partial\theta_1^\mu}
  \frac{\partial}{\partial\theta_{2\mu}},
  \label{eq:TraceOperator}
\end{equation}
which contracts one index in the first family with one index in the second family.
More generally, \(T_{ab}\) denotes the trace between the families \(a\) and \(b\).
In the present bi-form case the non-trivial trace is \(T_{12}\), since each family is
already antisymmetric.

The trace operator commutes with the spacetime d'Alembertian,
\begin{equation}
  [T_{ab},\Box]=0 .
\end{equation}
However, it does not commute off-shell with the full kinetic operator. To see this
explicitly, we first compute its commutator with \(d_c\). Since
\(d_c=\theta_c^\mu\partial_\mu\), one finds
\begin{equation}
  [T_{ab},d_c]
  =
  \delta_{ac}\delta_b
  +
  \delta_{bc}\delta_a .
  \label{eq:Tcommd}
\end{equation}
Moreover,
\begin{equation}
  [T_{ab},\delta_c]=0 ,
  \label{eq:Tcommdelta}
\end{equation}
because \(T_{ab}\) and \(\delta_c\) are both built out of derivatives with respect to
the auxiliary variables and spacetime derivatives commute with them. Therefore
\begin{align}
  [T_{ab},d_c\delta_c]
  &=
  [T_{ab},d_c]\delta_c
  +
  d_c[T_{ab},\delta_c]=
  \left(
  \delta_{ac}\delta_b
  +
  \delta_{bc}\delta_a
  \right)\delta_c .
\end{align}
Summing over \(c=1,2\), we obtain
\begin{equation}
  [T_{ab},d_1\delta_1+d_2\delta_2]
  =
  \delta_b\delta_a+\delta_a\delta_b .
\end{equation}
Since the divergences commute with each other, this gives
\begin{equation}
  [T_{ab},d_1\delta_1+d_2\delta_2]
  =
  2\delta_a\delta_b .
\end{equation}
Using
\begin{equation}
  \mathcal O=\Box-d_1\delta_1-d_2\delta_2 ,
\end{equation}
we finally find
\begin{equation}
  [T_{ab},\mathcal O]
  =
  -2\delta_a\delta_b .
  \label{eq:TcommO}
\end{equation}
Thus the trace operator does not commute with \(\mathcal O\) as an unconstrained
off-shell operator. The failure of commutativity is entirely controlled by the double
divergence of the field.

The double-copy field inherited from Lorenz-gauge single-copy fields satisfies the
double Lorenz conditions
\begin{equation}
  \delta_1\mathfrak{DC}_{p;p}=0,
  \qquad
  \delta_2\mathfrak{DC}_{p;p}=0 .
  \label{eq:DoubleLorenzAuxiliary}
\end{equation}
In components, these are
\begin{equation}
  \partial^\rho \mathfrak{DC}_{\rho\mu[p-1];\nu[p]}=0,
  \qquad
  \partial^\rho \mathfrak{DC}_{\mu[p];\rho\nu[p-1]}=0 .
\end{equation}
On the double-Lorenz subspace, the commutator \eqref{eq:TcommO} vanishes when
acting on the field:
\begin{equation}
  [T_{ab},\mathcal O]\mathfrak{DC}_{p;p}
  =
  -2\delta_a\delta_b\mathfrak{DC}_{p;p}
  =
  0 .
  \label{eq:TcommOweak}
\end{equation}
This is the precise sense in which the trace decomposition is compatible with the
kinetic operator in double Lorenz gauge.

Combining the previous results, we find the following. The kinetic operator commutes
exactly with the \(\mathrm{GL}(D)\) Young projectors. Furthermore, the trace operators commute with \(\mathcal O\) on the double-Lorenz
subspace. Hence, in the gauge-fixed sector relevant for the asymptotic double-copy analysis,
the decomposition into \(\mathrm{GL}(D)\) Young components and their trace descendants is
consistent with the quadratic dynamics. However, for the analysis carried out in this work the commutativity with the projectors of \(\mathrm{GL}(D)\) Young projectors is sufficient.
\section{Changing variables in the on-shell measure}\label{App:calc1}
Let us compute the on-shell measure in \(D_c=2p+2\) dimensions. We set
\(
d:=D_c-2=2p,
\)
and parametrize the momentum as
\begin{equation}
k^\mu
=
m\,t^\mu+\omega\,q^\mu(\vec w),
\end{equation}
where
\begin{equation}
t^\mu=(1,0,\ldots,0), \quad q^\mu(\vec w)
=
\frac12
\left(
1+|\vec w|^2,\,
2w^1,\ldots,2w^d,\,
1-|\vec w|^2
\right).
\end{equation}
Equivalently, the components of \(k^\mu\) are
\begin{equation}
k^0
=
m+\frac{\omega}{2}(1+|\vec w|^2), \quad 
k^i
=
\omega w^i,
\quad
k^{D_c-1}
=
\frac{\omega}{2}(1-|\vec w|^2),
\end{equation}
with $i=1,\ldots,d.$

We compute the Jacobian of
\((m,\omega,w^1,\ldots,w^d)
\mapsto
(k^0,k^1,\ldots,k^d,k^{D_c-1});
\)
the corresponding matrix is
\begin{equation}
\frac{\partial(k^0,k^1,\ldots,k^d,k^{D-1})}
{\partial(m,\omega,w^1,\ldots,w^d)}
=
\begin{pmatrix}
1 & \frac12(1+|\vec w|^2) & \omega w_1 & \cdots & \omega w_d \\[2mm]
0 & w^1 & \omega & & 0 \\
\vdots & \vdots & & \ddots & \\
0 & w^d & 0 & & \omega \\[2mm]
0 & \frac12(1-|\vec w|^2) & -\omega w_1 & \cdots & -\omega w_d
\end{pmatrix}.
\end{equation}
Since the first column is \((1,0,\ldots,0)^T\), its determinant reduces to the
determinant of the lower-right block; hence
\begin{equation}
\left|
\frac{\partial(k^0,k^1,\ldots,k^d,k^{D-1})}
{\partial(m,\omega,w^1,\ldots,w^d)}
\right|
=
\frac{\omega^d}{2}(1+|\vec w|^2).
\end{equation}
Therefore
\begin{equation}
d^{D_c}k
=
\frac{\omega^d}{2}(1+|\vec w|^2)\,
dm\,d\omega\,d^d\vec w.
\end{equation}
We now impose the on-shell condition. With mostly-plus signature,
\begin{equation}
    t^2=-1,
\quad
q^2=0,
\quad
t\cdot q=-q^0=-\frac12(1+|\vec w|^2);
\end{equation}
so
\begin{equation}
k^2
=
(m t+\omega q)^2
=
-m^2-m\omega(1+|\vec w|^2)=-m\left(m+\omega(1+|\vec w|^2)\right).
\end{equation}
It follows that
\begin{equation}
\delta(k^2)
=
\frac{\delta(m)}
{\omega(1+|\vec w|^2)}
+
\frac{\delta\!\left(m+\omega(1+|\vec w|^2)\right)}
{\omega(1+|\vec w|^2)};
\end{equation}
the factor \(\theta(k^0)\) selects the branch \(m=0\) since for \(m=0\),
\begin{equation}
k^0
=
\frac{\omega}{2}(1+|\vec w|^2)>0,
\end{equation}
while for
\(
m=-\omega(1+|\vec w|^2),
\)
we get
\begin{equation}
k^0
=
-\frac{\omega}{2}(1+|\vec w|^2)<0.
\end{equation}
Combining this with the Jacobian, we obtain
\begin{align}
d^{D_c}k\,\theta(k^0)\delta(k^2)
&=
\frac{\omega^d}{2}(1+|\vec w|^2)\,
\frac{\delta(\mu)}
{\omega(1+|\vec w|^2)}
d\mu\,d\omega\,d^d\vec w=
\frac12\,\omega^{d-1}\,
\delta(\mu)\,
d\mu\,d\omega\,d^d\vec w,
\end{align}
and after integrating over \(m\), this gives
\begin{equation}
d^{D_c}k\,\theta(k^0)\delta(k^2)
=
\frac12\,\omega^{d-1}\,
d\omega\,d^d\vec w.
\end{equation}
Since \(d=2p\), we finally get
\begin{equation}
d^{D_c}k\,\theta(k^0)\delta(k^2)
=
\frac12\,\omega^{2p-1}\,
d\omega\,d^{2p}\vec w
.
\end{equation}

\section*{Conflict of Interest, Funding and Data Availability}
The author declares no conflict of interest. This research received no external funding. No new data were created or analyzed in this study.

\bibliographystyle{JHEP} 
\bibliography{biblio}
\end{document}